\documentclass[journal]{IEEEtran}

\usepackage{graphicx}
\usepackage{epstopdf} 

\usepackage{amsmath,amsfonts}
\usepackage{array}
\usepackage{stfloats}
\usepackage{url}

\usepackage{cite}
\usepackage{booktabs}
\usepackage{amssymb}
\usepackage{xcolor}
\usepackage{soul}
\usepackage[acronym]{glossaries}

\DeclareMathOperator*{\minimize}{minimize}

\newcommand{\paperName}{Communication and Control Co-Design for Nonlinear Control-Non-Affine Wireless Systems with Limited Resources}

\newif\ifshowChanges
\showChangestrue

\newcommand{\change}[1]{%
	\ifshowChanges
	{\color{black}#1}%
    \else
    #1%
	\fi
}

\begin{document}


\newacronym{wncs}{WNCS}{wireless networked control systems}
\newacronym{ul}{UL}{uplink}
\newacronym{dl}{DL}{downlink}
\newacronym{rx}{RX}{receiver}
\newacronym{tx}{TX}{transmitter}
\newacronym{awgn}{AWGN}{additive white gaussian noise}
\newacronym{snr}{SNR}{signal-to-noise ratio}
\newacronym{sdr}{SDR}{signal to distortion ratio}
\newacronym{mse}{MSE}{mean squared error}
\newacronym{gpr}{GPR}{gaussian process regression}
\newacronym{gp}{GP}{gaussian process}
\newacronym{lqr}{LQR}{linear quadratic regulator}
\newacronym{bs}{BS}{base station}
\newacronym{aoi}{AoI}{age-of-information}
\newacronym{dare}{DARE}{discrete-time algebraic Riccati equation}
\newacronym{iiot}{IIoT}{industrial internet of things}
\newacronym{csi}{CSI}{channel state information}
\newacronym{ml}{ML}{machine learning}
\newacronym{sc}{SC}{sensor-controller}
\newacronym{ca}{CA}{controller-actuator}
\newacronym{cdf}{CDF}{cumulative distribution function}
\newacronym{urllc}{URLLC}{ultra-reliable and low-latency communication}
\newacronym{rnn}{RNN}{recurrent neural network}
\newacronym{lstm}{LSTM}{long short-term memory}
\newacronym{nmpc}{NMPC}{nonlinear model predictive control}
\newacronym{ilqr}{iLQR}{iterative linear quadratic regulator}
\newacronym{rl}{RL}{reinforcement learning}
\newacronym{cococo}{CoCoCo}{communication and control co-design}
\newacronym{dmd}{DMD}{dynamic mode decomposition}
\newacronym{edmd}{EDMD}{extended dynamic mode decomposition}
\newacronym{ae}{AE}{autoencoder}
\newacronym{dkac}{DKAC}{deep koopman affine with control}
\newacronym{dkuc}{DKUC}{deep koopman with control}
\newacronym{sdp}{SDP}{semidefinite programming }
\newacronym{nn}{NN}{neural network}
\newacronym{mimo}{MIMO}{multiple-input multiple-output}
\newacronym{los}{LOS}{line of sight}
\newacronym{nlos}{NLOS}{none line of sight}
\newacronym{siso}{SISO}{single-input single-output}
\newacronym{mpc}{MPC}{model predictive control}
\newacronym{dnn}{DNN}{deep neural networks}
\newacronym{dkn}{DKN}{deep koopman nonlinear}
\newacronym{lmi}{LMI}{linear matrix inequality}
\newacronym{gnn}{GNN}{graph neural network}
\newacronym{its}{ITS}{intelligent transportation systems}
\newacronym{ai}{AI}{Artificial Intelligence}

\title{\paperName}
\author{
\IEEEauthorblockN{
Rasika~Vijithasena\IEEEauthorrefmark{1}\IEEEauthorrefmark{2},~\IEEEmembership{Member,~IEEE,}
Rafaela~Scaciota\IEEEauthorrefmark{3}, ~\IEEEmembership{Member,~IEEE,}
Mehdi Bennis\IEEEauthorrefmark{1},~\IEEEmembership{Fellow,~IEEE}, \\and 
Sumudu~Samarakoon\IEEEauthorrefmark{1}\IEEEauthorrefmark{2}~\IEEEmembership{Member,~IEEE}
} \\
\IEEEauthorblockA{
	\small%
	\IEEEauthorrefmark{1}%
	Centre for Wireless Communication, University of Oulu, Finland \\
    \IEEEauthorrefmark{2}
    Infotech Oulu, University of Oulu, Finland \\
    \IEEEauthorrefmark{3}%
     CEA-Leti, Université Grenoble Alpes, France \\
	Email: \{rasika.vijithasena, mehdi.bennis, sumudu.samarakoon\}@oulu.fi, rafaela.scaciotasimoesdasilva@cea.fr 
}
}

\maketitle

\begin{abstract}
Maintaining control performance in \gls{wncs} with nonlinear and control-non-affine dynamics, where system behavior is nonlinear with respect to both states and control actions,
poses a significant challenge, particularly under limited communication resources.
Such systems are increasingly deployed in connected, autonomous, and remotely operated vehicles, where reliable control must be maintained despite constrained wireless communication.
This paper proposes a joint communication and control solution consisting of: i) a deep Koopman model capable of learning and mapping complex nonlinear dynamics into linear representations in an embedding space, predicting missing states, and planning control actions over a future time horizon; and ii) a scheduling algorithm that schedules sensor-controller communication based on Lyapunov optimization, which dynamically allocates communication resources based on control performance and resource availability. 
Control actions are computed within this embedding space using a \gls{lqr} to minimize the control objective.
The proposed model is evaluated under varying conditions and its performance is compared against \change{five} baseline models; 
a model that assumes systems are control-affine, a model that assumes identical control actions in the embedding and original spaces, an \gls{aoi}-based scheduler integrated with Koopman model, a \gls{nn}-based model that utilizes \gls{mpc} actions, and \change{an event-triggered scheduling approach combined with critic \gls{nn}-based nonlinear control}. 
The evaluation results indicate that the proposed model outperforms all baselines by achieving lower communication and control costs.
\end{abstract}


\glsresetall
\section{Introduction} \label{sec:1}

The advancement of communication technologies is poised to significantly enhance the performance of \gls{wncs} in vehicular and mobile applications, including connected and autonomous vehicles, unmanned aerial vehicles, \gls{its}, and remotely operated vehicles\cite{11318081, 8778746}.
By exploiting \gls{urllc}, \glspl{wncs} replace wired links with wireless communication among sensors, controllers, and actuators, enabling reliable low-latency control in dynamic, safety-critical environments~\cite{akyildiz20206g}.
This makes them well suited for environments where wired infrastructure is impractical or costly, vehicular systems, industrial automation, and remote monitoring~\cite{8778746}. 
However, wireless channels are inherently affected by multipath propagation, interference, fading, and shadowing, while high mobility in vehicular environments further increases channel variability, resulting in unpredictable latency and packet loss.
These challenges are compounded by limited bandwidth, transmission power, and battery constraints, which can degrade communication reliability and, consequently, control performance~\cite{8778746,bennis2018ultrareliable}. To address these challenges, \gls{cococo} has emerged as a promising approach by jointly optimizing communication and control policies to balance wireless resource constraints with control objectives~\cite{9779178,11318081, ma2026robust}.

In \gls{cococo} approach, sensor scheduling is essential for maintaining control performance under limited communication and resource constraints. 
Time-triggered scheduling~\cite{dahake2022effect} is simple but inefficient and lacks adaptability to system and network variations. 
\change{While event-triggered scheduling~\cite{huang2019event, qin2026event, qin2026adaptive} reduces unnecessary transmissions, it also better preserves system stability.} 
\change{Recent studies have also explored event-triggered and self-triggered approaches that determine state update decisions based on control-performance requirements to reduce unnecessary transmissions in nonlinear systems~\cite{qin2026event, qin2026adaptive, qin2026mixed}. 
However, these approaches do not explicitly optimize sensor transmissions under multiple communication-resource constraints, and existing studies often separate control and communication design.}
The \gls{aoi} based schedulers~\cite{klugel2019aoi} address the need for timely state updates but relying solely on \gls{aoi} thresholds is insufficient, as performance also depends on system dynamics, state deviations, and reliability. 
Prior studies have linked \gls{aoi} to estimation error and derived an \gls{aoi}-threshold-based transmission policy~\cite{klugel2019aoi}, applied reinforcement learning for \gls{aoi} optimization~\cite{elgabli2019reinforcement}, and used Lyapunov-based methods~\cite{girgis2021predictive} for joint scheduling and power allocation.
Nevertheless, these methods often increase complexity and are typically limited to simplified or single-agent settings.
Therefore, there is a need for scheduling algorithms that are directly aligned with control objectives.
Furthermore, most of the existing research on \gls{cococo} has focused on linear control systems, leveraging their mathematical tractability to design predictive control strategies~\cite{9889798}. 
But in the real world, most control systems, such as autonomous vehicles, unmanned aerial vehicles, and robotic applications, are often \textbf{nonlinear}, meaning their dynamics do not follow a linear relationship with the state of the system~\cite{adamy2022nonlinear}. 
In addition, they are frequently \textbf{control-non-affine}, which means that the relationship of control decisions with the dynamics of the system is not linear or directly separable.
This nonlinearity makes it significantly more difficult to accurately predict future system states and compute optimal control actions~\cite{sastry2013nonlinear}.

However, when extending these \gls{cococo} designs to nonlinear systems, it is possible to linearize the nonlinear dynamics around a local equilibrium point and approximate the behavior of the nonlinear system with a linear system in the neighborhood of that equilibrium point~\cite{tailor2011linearization, 9493202}.
This approximation enables the use of classical linear control techniques, such as the \gls{mpc} and \gls{lqr}, to determine control actions~\cite{sastry2013nonlinear}. 
However, this approach becomes inaccurate when the system states deviate farther from the equilibrium, where the linear approximation is not applicable. 
Furthermore, this approach cannot be applied when system dynamics are unknown.
Moreover, these techniques are inapplicable when the system dynamics are unknown or difficult to model, highlighting the need for more robust approaches to control nonlinear \gls{wncs}.

Recent advances in \gls{ml}, especially for time-series prediction, have improved the modeling of complex real-world systems. 
\change{Approaches such as \gls{dnn}~\cite{8404894}, \gls{rnn} (e.g., \gls{lstm}~\cite{bahdanau2014neural}), and \gls{gpr}~\cite{liu2020gaussian} have been widely explored, but present limitations.}
\gls{dnn}s require large training datasets, \gls{lstm}s lose accuracy over longer prediction horizons, and \gls{gpr}~\cite{vijithasena2024resource, girgis2021predictive} struggles with computational issues in high-dimensional nonlinear systems, and sensitivity to kernel selection.
\change{For nonlinear control tasks, methods such as \gls{nmpc}, \gls{ilqr}, critic \gls{nn}, and \gls{rl} are commonly used~\cite{redder2019deep,qin2026mixed,qin2026event,zhong2025decentralized, qin2026adaptive}}. 
However, \gls{nmpc} and \gls{ilqr} are often computationally intensive, limiting real-time applicability in high-dimensional systems.
\gls{rl} methods may require extensive training data and face challenges in generalization and scalability, particularly in \gls{wncs}~\cite{funk2021learning}. 
\change{Similarly, critic-network based approaches rely on accurate value-function approximation and may face challenges related to convergence and policy learning, particularly in complex nonlinear systems~\cite{konda1999actor}.}
%


Modern \gls{ml} draws inspiration from human learning, emphasizing internal representations, planning, and prediction with minimal trial-and-error.
Inspired by this, the concept of "world models" has emerged in \gls{ml} research~\cite{vafa2024evaluating}. 
These models learn internal representations of system dynamics for long-term prediction and decision-making without constant real-time feedback.
A promising framework in this context is the Koopman Operator theory~\cite{brunton2016koopman, koopman1932dynamical}, which enables transforming nonlinear dynamics into a representation (embedding) space, where system's evolution can be approximated by linear dynamics.
This global linearization enables the use of linear control methods for calculating control actions in the embedding space and long-horizon predictions, even in high-dimensional nonlinear systems~\cite{kaiser2021data}.
Recent studies have explored data-driven approaches, particularly \gls{dnn}-based methods, to jointly learn the embedding functions and the Koopman operator for real-time nonlinear control.
%
%

In~\cite{yeung2019learning} authors proposed a deep learning model for learning Koopman operators of nonlinear systems, but it focused only on multi-step prediction and did not address control.
Extending this line of work, the authors of~\cite{shi2022deep} proposed an end-to-end deep learning framework to jointly learn the Koopman embedding and Koopman operator, enabling state prediction for nonlinear systems and computing control decisions using \gls{lqr}, with an auxiliary control network to model state-dependent nonlinearities in the control input. 
Although effective for control-affine systems, it lacks a conversion mechanism for applying control actions from the latent space to the real space in nonlinear control-non-affine settings, limiting its applicability.
Furthermore,~\cite{vinod2024system} presented a Koopman-based approach for determining optimal control in nonlinear control systems, but it also does not address the challenge of mapping control actions from the embedding space back to the original space, a problem that has been highlighted in prior literature.
In the context of \gls{wncs}, the work by~\cite{9889798} introduces a two-way Koopman autoencoder framework, using a sensing Koopman \gls{ae} to predict missing states and a controlling Koopman \gls{ae} to predict missing control actions caused by packet losses. 
However, it assumes the system is nonlinear and control-affine and the control action in the embedding space is equivalent to the action in real space. 
These assumptions could lead to inaccuracies in prediction outcomes.
Therefore, a gap still exists in the literature regarding the prediction and control of nonlinear, control-non-affine \gls{wncs} systems without compromising generality. 

In this paper, we present a novel \gls{cococo} framework for nonlinear, control-non-affine \gls{wncs}.
Toward this end, we propose a solution consisting of (i) a Deep Koopman operator-based model that utilizes the world model concept to predict system states and plan control actions in the embedding space, and (ii) a Lyapunov optimization-based scheduling algorithm that optimizes the utilization of limited communication resources.
To the best of our knowledge, existing \gls{cococo} approaches have not jointly integrated Lyapunov optimization-based scheduling with Koopman operator-based predictive control for nonlinear control-non-affine \gls{wncs}.
Specifically, we map the original system states and control actions into separate linear embedding spaces, enabling the nonlinear system dynamics to be approximated by linear evolution in the latent domain.
Within this learned representation space, we perform state prediction and control action computation instead of operating directly in the original nonlinear state space. 
This transformation allows the nonlinear dynamics to be represented in a linear form, thereby facilitating multi-step state prediction and control.
It enables us to transform the embedding space control actions to the original space (referred to as control action decoding), thus resolving a limitation of prior research~\cite{shi2022deep}.
Then the joint control and communication in \gls{wncs} are carried out by three tasks:
\begin{enumerate}
    \item Sensor-to-controller communication scheduling, using Lyapunov optimization to minimize the number of transmissions and thereby optimize communication resource usage.
    \item Prediction of state in the embedding space using the Koopman operator, with control actions computed via \gls{lqr}.
    \item Planning future control actions for multiple consecutive timesteps and sending them to the actuator to cache when the communication is reliable, to handle possible losses in the controller-actuator communication link.
\end{enumerate}

The Deep Koopman model is trained using self-supervised learning techniques, allowing the model to learn nonlinear, control-non-affine system dynamics directly from data. 
We validate our proposed method on two control systems: a double pendulum connected by a spring (representing a nonlinear, control-non-affine system) and the classic cart pole (representing a control-affine system). 
The proposed model's performance is evaluated under various conditions, including different \gls{snr} thresholds and control design parameters, and compared against existing baseline models.


The paper is structured as follows. 
Section~\ref{sec:2} introduces the system model architecture.
Section~\ref{sec:3} formulates the joint communication and control problem, and Section~\ref{sec:4} presents the proposed solution.
In Section~\ref{sec:5}, numerical evaluations and results are provided.
Section~\ref{sec:6} concludes the paper.

\textit{\textbf{Notation}}: Scalars are represented by lowercase letters, while sets are indicated using calligraphic letters. 
Bold lowercase letters represent column vectors, and bold uppercase letters are used for matrices.
Real valued $D$ dimensional vector is denoted by $\mathbb{R}^D$.
Size of $D \times D$ real-valued matrix, complex valued matrix and positive semi-definite matrix are represented by $\mathbb{R}^{D \times D}, \mathbb{C}^{D \times D}$ and $\mathbb{S}^{D}$ respectively. 
Statistical expectation is denoted by $\mathbb{E}[.]$ and maximum value of two values is represented as $\max\{.,.\}$.
The operators $\|. \|$, $ (.)^T$ represents euclidean norm and trace respectively.
While the probability is represented as Pr(.) and the \gls{cdf} function of $h$ is denoted by $F_h(.)$.
A complex Gaussian distribution with mean $\mathbf{m}$ and covariance  $\mathbf{R}$ is denoted by $\mathcal{CN}(\mathbf{m}, \mathbf{R})$.

\section{System Model}\label{sec:2}

\begin{figure}
    \centering
    \includegraphics[width=1\linewidth]{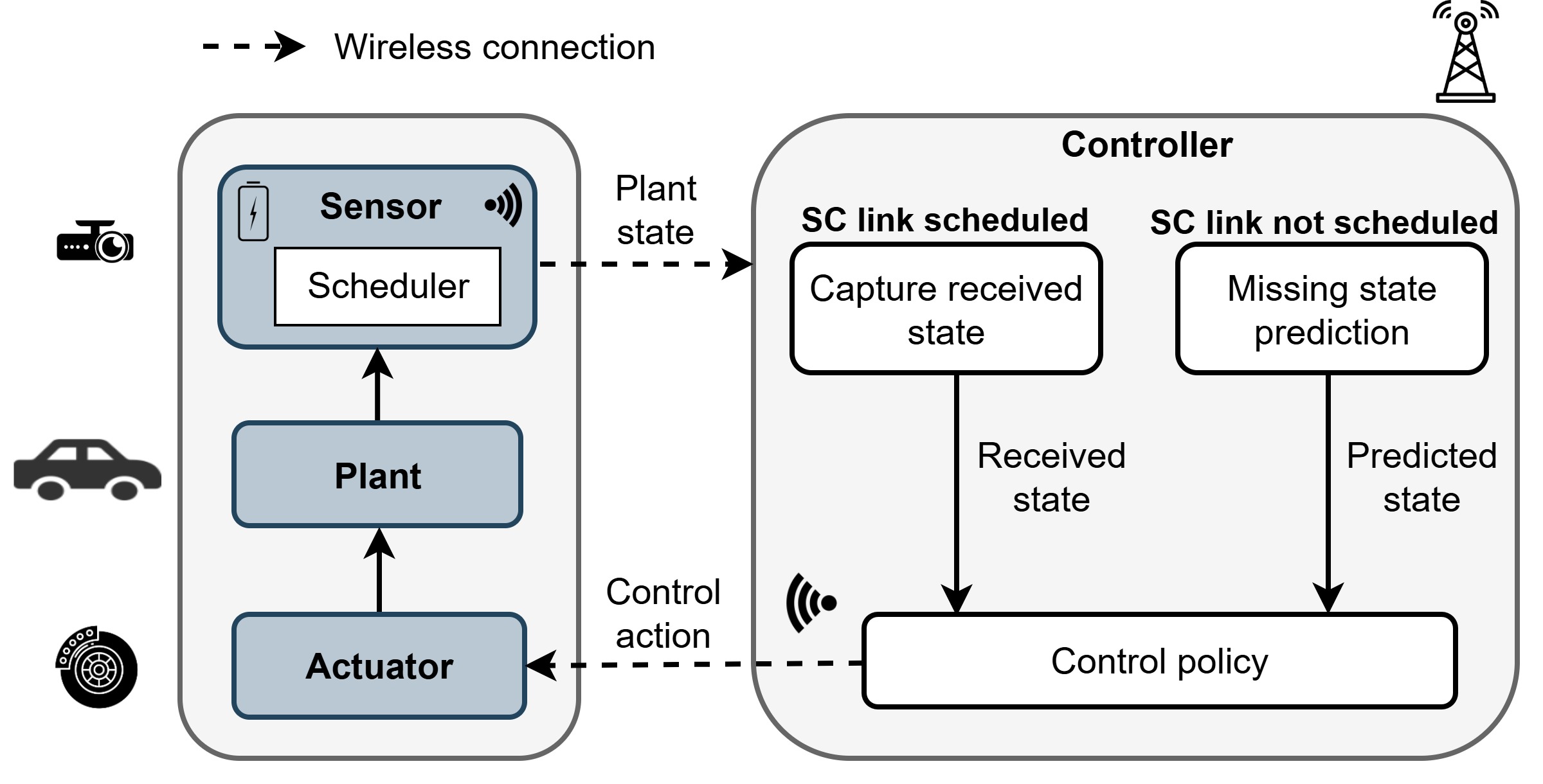}
    \caption{The system model of a \gls{wncs} setting illustrating a plant, sensor, actuator and controller where the controller calculates control actions using either predicted state or received state.}
    \label{fig:system_model}
\end{figure}


We consider a non-linear, control-non-affine \gls{wncs} setting consisting of a plant, sensor, controller, and actuator as presented in Fig.~\ref{fig:system_model}. 
The sensor and actuator are located in the plant, while the controller is located separately in a \gls{bs}.
Communication between the \gls{sc} and the \gls{ca} is conducted over wireless links.
The sensor captures the $D$-dimensional plant's state $\mathbf{x}_{t} = [{x}_{t}^d]_{d \in \{1,...,D\}}$ at each time $t$ and sends it to the controller over a wireless connection.
Then, with the received sensor state, the controller computes and sends the $D'$-dimensional control action $\mathbf{u}_{t} \in \mathbb{R}^{D'} $ to the actuator through a wireless channel, which is then applied to the plant.
The physical plant is modeled as a deterministic discrete-time non-linear control-non-affine system given as~\cite{9889798, KORDA2018149, mamakoukas2023learning},
\begin{equation}\label{eq:state_dynamic}
    \mathbf{x}_{t+1} = \mathrm{f}(\mathbf{x}_{t},\mathbf{u}_{t})
\end{equation}
where $\mathrm{f}\colon\mathbb{R}^D \times \mathbb{R}^{D'} \to \mathbb{R}^D$ is a non-linear function describing the state transition. 

The sensor is powered by a battery, with the available battery power at each time $t$ is denoted by $p_{\text{b},t}$.
Battery power is consumed for sensing the states of the plant and \gls{sc} communication.
Consequently, the battery power dynamics evolve by depleting the available battery power by $p_{\text{s},t}$ for sensing and $p_{\text{SC},t}$ for \gls{sc} transmission at each time $t$. 
We assume that the battery is initially fully charged with an initial battery power $P_{\text{full}}$, and it is recharged every $T$ time units.
Furthermore, the actuator includes a cache memory to store received control actions, allowing actuator to apply previously stored control action during \gls{ca} communication failures.

\subsection{Wireless Communication Model}\label{subsec:wireless_comm_model}

The system is assumed to be \gls{siso} for both the \gls{sc} and \gls{ca} links, where a single antenna is used at both the transmitter and the receiver.
The channels between the \gls{sc} and \gls{ca} links are subject to Rician fading with \gls{los} factor $\kappa_i$ where $i \in \{\text{SC}, \text{CA}\}$. 
Rician fading accounts for the presence of a dominant \gls{los} component, which is often observed in structured environments characterized by organized layouts and controlled object placement.
Such conditions are typical in scenarios where \gls{wncs} are deployed, such as autonomous vehicle networks and \gls{iiot} settings~\cite{abdi2002estimation}. 
The channel coefficient ${h}_{i,t}$ is defined as~\cite{proakis2008digital},
\begin{equation}
\textstyle
    {h}_{i,t} = \sqrt{\frac{\kappa_i}{1+\kappa_i}} \bar{{h}}_{i,t} + \sqrt{\frac{1}{1+\kappa_i}} \Tilde{{h}}_{i,t},
\end{equation}
where $\Tilde{{h}}_{i,t} \in \mathbb{C}$ is \gls{nlos} component modeled as a complex Gaussian variable with independent and identically distributed (i.i.d.) random entries drawn from a symmetric complex Gaussian distribution with zero mean and variance $\mathbf{\sigma}^2$ denotes as,  $ \mathcal{CN}(\mathbf{0},\mathbf{\sigma}^2)$. 
The LOS component $\bar{{h}}_{i,t} = e^{j \varphi}$ where $\varphi$ is the corresponding \gls{los} phase shift between transmitter and receiver antennas \cite{souto2024analog, zhao2017capacity}.
\change{The path-loss coefficient for vehicle $i$ is modeled as \cite{souto2024analog},
\begin{equation}
\vartheta_i = \left(\frac{c}{4\pi f_c}\right)^2 d_i^{-\varrho},
\end{equation}
where $c$ is the speed of light, $f_c$ is the carrier frequency, $d_i$ is the transmitter–receiver distance, and $\varrho$ is the path-loss exponent.} 
Accordingly, the \gls{snr} is given by~\cite{9493202},
 \begin{equation} 
 \label{eq11}
 \gamma_{i,t} = \frac{p_{i,t} \vartheta_\text{i} | {h}_{i,t} |^{2}}{N_{0}\omega },
 \end{equation}
where $p_{i,t} \in [0, P_{\text{max}}]$ corresponds to the transmission power and $P_{\text{max}}$ is the maximum transmission power.
Bandwidth and noise power spectral density is given by $\omega$ and ${N_{0}}$, respectively. 
A packet is successfully transmitted if the instantaneous \gls{snr} at the destination link $\gamma_{i,t}$, for $i \in \{\text{SC}, \text{CA}\}$, exceeds the \gls{snr} threshold $\gamma_{0} = 2^{R_b}-1$, corresponding to a spectral efficiency of $R_b$ bits/s/Hz under the Shannon limit. 
To ensure reliable communication, we consider if the received \gls{snr} exceeds a predefined threshold, the resulting data rate allows reliable decoding of the transmitted packet.
Otherwise, the packet is assumed lost.

\subsection{Sensor-Controller Link Scheduling}

Due to the limited power availability at the sensor, it is assumed that the sensor employs a scheduler for the \gls{sc} transmission. 
Let $a_t$ be the indicator of \gls{sc} link scheduling defined as follows:
\begin{equation}\label{eq:scheduling_indicator}
a_t = \begin{cases} 
1 , & \text{if \gls{sc} link is scheduled}, \\
0 , & \text{otherwise}.
\end{cases}
\end{equation}
When $a_t = 1$, the system state is transmitted and because of that the controller can compute the control actions. 
In the absence of \gls{sc} communication, the controller predicts the system state, $\hat{\mathbf{x}}_t$, using past states, and calculates control actions. 
In that sense, we consider $\Tilde{\mathbf{x}}_t$ as the system state that the controller uses to compute control actions at each time $t$, 
\begin{equation}\label{eq:state_in_controller}
\Tilde{\mathbf{x}}_t = \begin{cases} 
\mathbf{x}_t, & \text{if $a_t = 1$}, \\
\hat{\mathbf{x}}_t = \hat{f}(\Tilde{\mathbf{x}}_{t-1}, \mathbf{u}_{t-1}) , & \text{otherwise},
\end{cases}
\end{equation}
where $\hat{f}(.)$ is a mapping function from the past state and past control action to the next state, possibly used in a recursive manner.

\subsection{Controller-Actuator Link}

The controller computes control actions based on $\Tilde{\mathbf{x}}_t$ and sends them to the actuator to be applied to the plant.
Since the \gls{ca} link is wireless, it is susceptible to communication failures caused by poor channel conditions at a given time. 
If the actuator does not receive control action because of that, the system may degrade control performance as it could drift into unstable regions due to the absence of control. 

Therefore, to mitigate the impact of such communication failures, the controller needs to calculate a sequence of  $N_c$ future control actions, denoted as $ [{\mathbf{u}}_t^\tau]_{\tau \in \{t,...,t+N_c \}}$ and transmit them to actuator to cache.
In the event of a \gls{ca} link failure, the actuator applies the cached control action $\hat{\mathbf{u}}_t = {\mathbf{u}}_{t'}^t$ where $t'$ is the most recent time step at which the control actions were successfully received, and the delay satisfies $ t-t' < N_c$.
In that sense, the control action applies to the plant $\Tilde{\mathbf{u}}_t$ at time $t$ can be represented as,
\begin{equation}\label{eq:action_in_actuator}
\Tilde{\mathbf{u}}_t = \begin{cases} 
\mathbf{u}_t, & \text{if \gls{ca} link succeed}, \\
\hat{\mathbf{u}}_{t} & \text{otherwise}.
\end{cases}
\end{equation}

\section{Joint Communication and Control Problem} \label{sec:3}

Maintaining control performance in nonlinear and control-non-affine systems is inherently difficult due to the complexity of their dynamics. 
This difficulty is further exacerbated when \gls{sc} and \gls{ca} links rely on wireless communication, which introduces uncertainties and potential communication failures that compromise control accuracy.
Therefore, maintaining effective closed-loop performance in such systems demands an efficient approach to ensure reliable control and communication.

We define a control cost $J_t$ to quantify the control objective. 
This cost is combined with two costs: a stability cost, which measures the deviation of the system from a desired state, and a control-action cost, which reflects the magnitude of the applied control action.
In traditional control systems, the control cost $J_t$ is typically defined as~\cite{scokaert1998constrained},
\begin{equation}\label{eq:traditional_stabilitycost}
    J_t = (\mathbf{x}_t - \mathbf{x}_{0} )^T \mathbf{Q} (\mathbf{x}_t - \mathbf{x}_{0}) + \mathbf{u}_t^T \mathbf{B} \mathbf{u}_t,
\end{equation}
where $\mathbf{Q} \in \mathbb{S}^D$ and $\mathbf{B} \in \mathbb{R}^{D' \times D'}$ are control system design parameters, and $\mathbf{x}_0$ is the desired state. 
However, in our case, when calculating the control cost $J_t$, we consider the $\Tilde{\mathbf{x}}_t$ instead of the state $\mathbf{x}_t$ because the controller calculates the control action based on it. 
Similarly, since the control effort in $J_t$ is based on the action applied to the plant, we consider the control input $\Tilde{\mathbf{u}}_t$, which is the action applied by the actuator.
Therefore, the control cost $J_t$ for our system is defined as,
\begin{equation}\label{eq:our_stabilitycost}
    J_t = (\Tilde{\mathbf{x}}_t - \mathbf{x}_{0} )^T \mathbf{Q} (\Tilde{\mathbf{x}}_t - \mathbf{x}_{0}) + \Tilde{\mathbf{u}}_t^T \mathbf{B} \Tilde{\mathbf{u}}_t.
\end{equation} 

Due to scheduled \gls{sc} transmissions, $\Tilde{\mathbf{x}}_t = \mathbf{x}_t$ does not always hold and thus the controller relies on past data to predict the current state and compute the corresponding control action.
Since the accuracy of this prediction directly determines the accuracy of $\Tilde{\mathbf{u}}_t$ and, in turn, the resulting cost $J_t$, we must explicitly account for the state prediction error.
The state prediction error is denoted as $E(\Tilde{\mathbf{x}}_t)$ for the system state at the controller, at each time.
Specifically, when $a_t = 1$, the prediction error $E(.) = 0$ because $\Tilde{\mathbf{x}}_t = \mathbf{x}_t$.
Otherwise, the prediction error is influenced by the freshness of system state and the applied control action $\Tilde{\mathbf{u}}_t$ corresponding to the given state $\Tilde{\mathbf{x}}_t$. 

Moreover, \gls{aoi} quantifies how up-to-date the state information is by measuring the time elapsed between successive updates. 
The \gls{aoi} increases over time linearly and can be expressed as:
%
\begin{equation} 
\label{eq:aoi}
\beta_{t} = 1 + (1 - a_t)\beta_{t-1},
\end{equation}
where $\beta_{t}$ corresponds to the \gls{aoi} of the control system at time $t$.
Hence, we can represent the prediction error at time $t$ as,
\begin{equation}\label{eq:prediction_error_original}
E(\Tilde{\mathbf{x}}_t) = (1 - a_t) E' (\Tilde{\mathbf{u}}_t, \beta_t |\Tilde{\mathbf{x}}_t ),
\end{equation}
where ${E}'(.)$ is a state prediction error function for given $\Tilde{\mathbf{x}}_t$.

Furthermore, calculating $N_c$ consecutive future control actions is particularly challenging for nonlinear, control-non-affine systems due to the inherent complexity of predicting their dynamics. 
Since each control action depends on the system state at its corresponding time step, accurate prediction of future states is essential. 
Therefore, reliable state prediction becomes a critical requirement for computing accurate control actions over the prediction horizon.

Importantly, each \gls{sc} transmission and sensing operation consumes battery power, which is limited. 
In our setting, sensing is assumed to occur continuous and cannot be reduced.
However, the number of \gls{sc} transmissions can be minimized to conserve energy. 
That said, reducing the frequency of \gls{sc} transmissions increases the prediction error, which may lead to degraded control performance.
Therefore, an optimal \gls{sc} transmission policy must balance the trade-off between prediction accuracy and energy efficiency.

Therefore, the objective of this research is to design communication decision variables such as the \gls{sc} scheduling indicator,
\gls{sc} transmission power and the control system decision variable (control action) to minimize \gls{sc} transmissions while maintaining effective closed-loop control performance. In this view, the joint control and communication problem is formulated as,
\begin{subequations}\label{main_problem}
\begin{align}
\minimize_{\mathbf{u}_t , a_{t}, 
p_{\text{SC},t}}  &\,
\textstyle\frac{1}{T} \left[\sum_{t=1}^{T} J_t + \lambda \sum_{t=1}^{T} a_{t}  \right]\label{eq:mainProblem}\\
\text{s.t.} \quad  &
\label{eq:c}
\change{a_{t} \gamma_0 \leq \gamma_{\text{SC},t} } , \qquad\forall t,\\
\quad  &
\label{eq:c1}
0 \leq p_{\text{SC}, t} \leq P_{\text{max}}, \qquad\forall t,\\
\quad  &
\label{eq:c2}
\beta_{t} = 1 + (1-a_{t})\beta_{t-1},  \qquad\forall t, \\
\quad  &
\label{eq:c3}
p_{\text{b},\psi T} = P_{\text{full}},  \\
\quad  &
\label{eq:c4}
p_{\text{b},t+1} = [p_{\text{b},t} - a_{t} p_{\text{SC},t} - p_{\text{s},t} ]^+, \qquad\forall t, \\
\quad  &
\label{eq:c6}
\Tilde{\mathbf{x}}_t = a_{t} \mathbf{x}_t + (1 - a_{t}) \hat{\mathbf{x}}_t, \qquad\forall t, \\
\quad  &
\label{eq:c7}
\Tilde{\mathbf{u}}_t = a'_{t} \mathbf{u}_t + (1 - a'_{t}) {\mathbf{u}}_{t'}^{t}, ~\forall t, (t- t') < N_c, \\
\quad  &
\label{eq:c5}
E( \Tilde{\mathbf{x}}_{t} ) \leq \delta,  \qquad\forall t, 
\end{align}
\end{subequations}
%
where $\delta$ is a threshold for prediction error and $\psi \in \mathbb{N}$. 
The $\lambda$ is a weighting parameter which scales the impact of $a_t$, allowing it to be meaningfully added with $J_t$ since the two terms in the objective function may have different magnitudes and unit. 
The status of the \gls{ca} link is represented by the indicator variable $a'$, where $a' = 1$ indicates successful \gls{ca} link at time $t$ and $a'=0$ denotes a failure.
Furthermore, the optimization problem is repeatedly solved for $T$ time slots while at every $t = \psi T$, we consider the battery is fully recharged, and $p_{b,t}$ is restored to the initial value $P_{\text{full}}$.


The objective in~\eqref{eq:mainProblem} represents the total cost, which is defined as the time-averaged combination of the control cost and number of \gls{sc} transmissions.
The constraint~\eqref{eq:c}  guarantees that the \gls{sc} link must satisfy the \gls{snr} condition $\gamma_{\text{SC},t} \geq \gamma_0$ to enable the successful communication when $a = 1$.
The \gls{sc} transmission power is bounded between $0$ and $P_{\text{max}}$ and is shown in constraint~\eqref{eq:c1}.
The evolution of \gls{aoi} is defined by constraint~\eqref{eq:c2}, and \gls{aoi} accumulates when the \gls{sc} link is not scheduled.
The constraint~\eqref{eq:c3} ensures that the sensor battery is recharged every $T$ time slots, and the constraint~\eqref{eq:c4} represents the battery power update where the battery power is consumed by sensing and \gls{sc} transmission and ensures non-negative battery power.
The system state that controller uses to calculate control action at time $t$ is represented in constraint~\eqref{eq:c6}, 
and the control action that applies on the plant at time $t$ is represented in constraint~\eqref{eq:c7}.
The constraint in~\eqref{eq:c5} limits the expected state prediction error to maintain within a predefined threshold \change{$\delta \geq 0$}, ensuring reliable control decisions.
Furthermore, the evolution of system state $\mathbf{x}_{t}$ defined by the~\eqref{eq:state_dynamic}, is a implicit constraint and it models the nonlinear dynamics of the plant. 
Note that~\eqref{eq:c}-\eqref{eq:c4} constraints are affected directly by scheduling decision variable, and~\eqref{eq:c6}-\eqref{eq:c5} is affected by both scheduling and control variables. 
While~\eqref{eq:state_dynamic} is only affected by the control decision variable.

\section{Proposed Solution} \label{sec:4}

To address the challenges resulting from the nonlinear, control-non-affine nature of the system dynamics, it is essential to obtain an accurate linear representation of the underlying nonlinear control system.
If such a linear approximation captures the system's dominant behavior with sufficient accuracy, then continuous communication may no longer be necessary to maintain control performance.
However, linearization inherently introduces approximation errors induced by the deviation between the nonlinear system dynamics and the linear approximation.
These residual errors can be effectively mitigated by imposing a constraint in~\eqref{eq:c5}.
Once an appropriate linear model is obtained, the problem~\eqref{main_problem} can be decoupled into two subproblems: (i) the control subproblem and (ii) the communication subproblem.

\subsection{Koopman Model for State Prediction and Control Action Planning}

The control subproblem is addressed here, which focuses on minimizing the control cost while satisfying the constraint imposed by the control system's nonlinear dynamics.
The control subproblem is formulated as,
%
%
\begin{equation}  \label{eq:control_sub_problem}
\underset{  \mathbf{u}_t  }{\minimize}  \qquad
\textstyle
\frac{1}{T}\sum_{t=1}^{T} J_t   
\qquad 
\text{s.t.}
\quad 
\eqref{eq:state_dynamic} , \eqref{eq:c7},
\end{equation}
with the nonlinear system dynamics constraint.
Here, we do not consider the constraint~\eqref{eq:c6} assuming it is enforced while solving this problem. 

Due to the inherent complexity in predicting states and computing control actions for nonlinear, control-non-affine systems, we utilize the Koopman operator to linearize non-linear system dynamics, which facilitates state prediction and allows for the application of linear control methods such as \gls{lqr}. 
\change{Accordingly, we first review the Koopman operator theory for systems with control inputs}, which forms the mathematical foundation of the proposed solution.

\subsubsection{Preliminary: Koopman Operator with Control}

To obtain a linear representation in an embedding space for the nonlinear, control-non-affine dynamics with~\eqref{eq:state_dynamic}, we consider the Koopman operator with control actions~\cite{proctor2018generalizing, kaiser2021data, mamakoukas2021derivative, brunton:modernKoopman}. 
\change{ Let ${g}\colon \mathbb{R}^D \times \mathbb{R}^{D'} \to \mathbb{R}$ denote the real-valued embedding functions of the system state and control input, where the embedding functions belong to an infinite-dimensional Hilbert space $\mathcal{H}$ \cite{berberian1999introduction, khosravi2023representer}.
For the generic nonlinear control system setting, the Koopman operator $\mathcal{K}\colon \mathcal{H} \to \mathcal{H}$ is an infinite-dimensional linear operator acting on observables defined over the extended state-input space as,
}
%
\begin{equation}\label{eq:k_operator}
    \mathcal{K}g(\mathbf{x}_t ,\mathbf{u}_t) = g (\mathrm{f} (\mathbf{x}_{t},\mathbf{u}_{t}  ) ,\mathbf{u}_{t+1} ) = g(\mathbf{x}_{t+1} ,\mathbf{u}_{t+1}).
\end{equation} 
According to~\eqref{eq:k_operator}, an infinite-dimensional linear dynamical system is defined by the Koopman operator $\mathcal{K}$, through which $g(\mathbf{x}_t, \mathbf{u}_t)$ is advanced to the next time step $t+1$.
\change{Furthermore, this represents the generic Koopman with control formulation, in which the embedding functions are defined over both the system state and the control action. 
The evolution of the control component depends on how the control action is generated, and can therefore be incorporated according to the considered input or control setting \cite{proctor2018generalizing, kaiser2021data}.
Thus, the generic formulation provides a representation of the evolution of the state and control embedding functions without requiring the underlying state dynamics themselves to be linear.

Although $\mathcal{K}$ is linear, there exist computational and representation challenges due to its infinite dimensionality.
Therefore, rather than finding the evolution of all embedding functions belonging to infinite-dimensional $\mathcal{H}$ space, we need to find an invariant subspace spanned by a finite set of embedding functions.
In modern data-driven approaches, neural networks can be used to
learn such a representation by mapping the original state and control
variables into a finite-dimensional latent space\cite{lusch2018deep, han2020deep}.}
%
Towards this, a finite-dimensional approximation of the Koopman operator can
be represented by a Koopman matrix $\mathbf{K} \in \mathbb{R}^{q \times q}$ in a given Koopman invariant subspace as,
\begin{equation}\label{eq:k_matrix}
    \mathbf{K}\mathbf{g}(\mathbf{x}_t ,\mathbf{u}_t) = \mathbf{g}(\mathbf{x}_{t+1} ,\mathbf{u}_{t+1} ),
\end{equation}
where $\mathbf{g}$ represents the finite-dimensional vector of learned embedding functions, and $\mathbf{K}$ denotes the corresponding finite-dimensional approximation of the Koopman operator. 
The matrix $\mathbf{K}$ therefore captures the approximately linear evolution of the learned latent representation, providing a basis for applying linear control techniques to the underlying nonlinear dynamics.

To obtain a finite-dimensional approximation of the Koopman operator, we partition the embedding functions into state and control action embeddings, enabling the independent learning of state and control embeddings, following the formulation in \cite{mondal2024efficient, mamakoukas2023learning}.
Accordingly, the \eqref{eq:k_matrix} can be rewritten as,
\begin{equation}\label{eq:K_matrix_decomposed}
\begin{bmatrix}
\mathbf{g}_{x}(\mathbf{x}_{t+1}) \\
\mathbf{g}_{u}(\mathbf{u}_{t+1})
\end{bmatrix}
=
\begin{bmatrix}
\mathbf{K}_{x} &  \mathbf{K}_{u}\\
\mathbf{K}_{21} &  \mathbf{K}_{22} 
\end{bmatrix}
\begin{bmatrix}
\mathbf{g}_{x}(\mathbf{x}_t) \\
\mathbf{g}_{u}(\mathbf{u}_t)
\end{bmatrix}  
\end{equation}
\change{
where $\mathbf{g}_x\colon \mathbb{R}^{D}  \to \mathbb{R}^{q} $ contains Koopman embedding functions that only related to the system state, and $\mathbf{g}_u\colon \mathbb{R}^{D'}  \to \mathbb{R}^{q'}$ contains $q'$-dimensional Koopman embedding functions that only related to the control actions.}
In this view, the matrices related to state transition and control action dynamics are represented as $\mathbf{K}_{x} \in \mathbb{R}^{q \times q}$ and $\mathbf{K}_{u} \in \mathbb{R}^{q \times q'}$. 
The Koopman matrix is represented as $\mathbf{K} \in \mathbb{R}^{(q+q') \times (q+q')}$.
Furthermore, $\mathbf{K}_{21} $ and $\mathbf{K}_{22}$ are matrices which represent values for respective embedding functions in the $\mathbf{K}$.

\change{
In the setting considered in this work, however, the control action $\mathbf{u}_t$ is treated as an exogenous input supplied by the controller at each time step.
Specifically, $\mathbf{u}_{t+1}$ represents the newly selected control action at time step $t+1$, rather than being derived from the previous control action $\mathbf{u}_t$. 
Thus, $\mathbf{u}_t$ is not considered an autonomous state variable and no separate dynamical model is assumed for its temporal evolution, i.e., $\mathbf{K}_{21}$ and $\mathbf{K}_{22}$ are non-deterministic~\cite{proctor2018generalizing, mamakoukas2021derivative, brunton:modernKoopman}.
Therefore, the Koopman representation is used to model the evolution of the system state under the currently applied control action, rather than to predict the future control action. 
Accordingly, from the generic state-input representation in~\eqref{eq:K_matrix_decomposed}, we consider the state-propagation component as
\begin{equation}\label{eq:exogeneous_u}
\begin{bmatrix}
\mathbf{g}_{x}(\mathbf{x}_{t+1}) 
\end{bmatrix}
=
\begin{bmatrix}
\mathbf{K}_{x} &  \mathbf{K}_{u} 
\end{bmatrix}
\begin{bmatrix}
\mathbf{g}_{x}(\mathbf{x}_t) \\
\mathbf{g}_{u}(\mathbf{u}_t)
\end{bmatrix}.
\end{equation}
Equivalently,
\begin{equation}\label{eq:embedded_equation}
\mathbf{g}_{x}(\mathbf{x}_{t+1}) = \mathbf{K}_{x}\mathbf{g}_{x}(\mathbf{x}_t)  + \mathbf{K}_{u} \mathbf{g}_{u}(\mathbf{u}_{t}).
\end{equation}
This allows the derivation of a linear system in the embedding space and unlike control-affine formulations, where the control input enters linearly, the nonlinear embedding $\mathbf{g}_{u}(\cdot)$ allows $\mathbf{K}_{u} \mathbf{g}_{u}(\mathbf{u}_{t})$ to model the nonlinear effect of the control input on the system dynamics, thereby allowing control-non-affine dynamics to be represented by a linear evolution in the learned latent space.
Next, we propose our Koopman-based \gls{dnn} model based on this formulation.

}

\subsubsection{Proposed Koopman Model Architecture}

The proposed \gls{dnn} based Koopman architecture enables the linearization of nonlinear dynamics in the embedded space, allowing for accurate system state predictions and optimal control action computations using linearized dynamics. 
The architecture consists of four main components: (i) state encoder layer, which implement the embedding functions $\mathbf{g}_x$, (ii) control action encoder layer, which implement the embedding functions $\mathbf{g}_u$, (iii) two linear fully connected layers, responsible for finding finite dimensional Koopman matrices $\mathbf{K}_x$ and $\mathbf{K}_u$, and (iv) a decoder layer, which serves as the inverse of $\mathbf{g}_u$. 
The Koopman model operates in two distinct phases: 
(i) \emph{training phase}, which focuses on learning the model parameters using the training data, and 
(ii) \emph{inference phase}, where the trained model is used to predict system states and to compute optimal control actions.

\begin{figure}[t]
    \centering
    \includegraphics[width=1\linewidth]{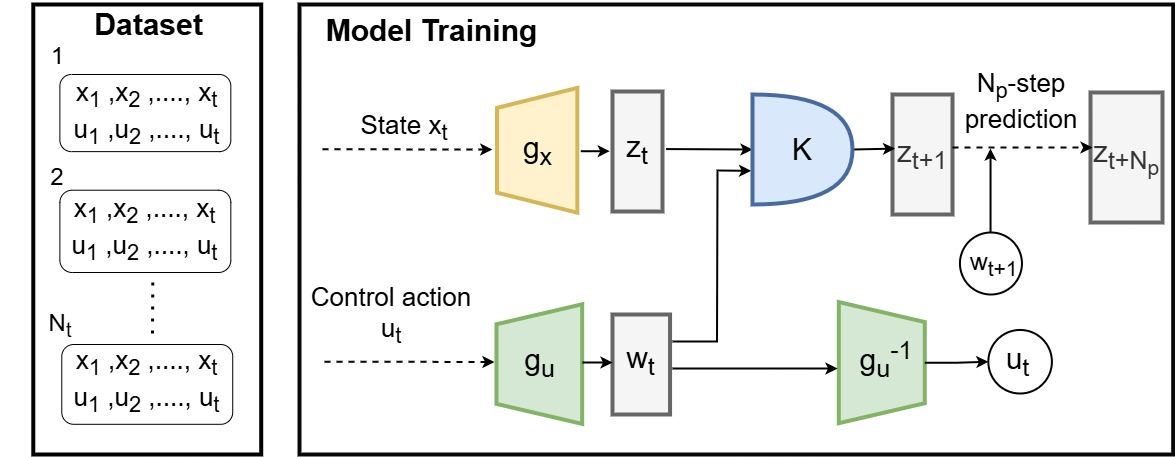}
    \caption{The training process of the proposed Koopman model.}
    \label{fig:model_training}
\end{figure}

\begin{figure}[t]
    \centering
    \includegraphics[width=1\linewidth]{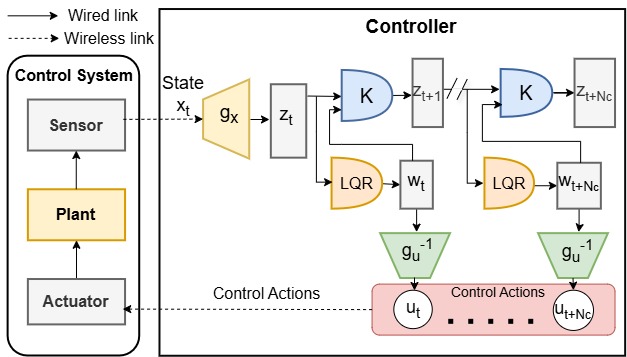}
    \caption{The process of predicting states and calculating control actions using the proposed model.}
    \label{fig:model_inference}
\end{figure}

The training phase focuses on learning the Koopman-based \gls{dnn} model that enables the linearization of nonlinear system dynamics in the embedding (latent) space. 
The proposed model architecture
as shown in Fig.~\ref{fig:model_training} consists of four key components:

\begin{enumerate}
     \item State embedding layer $\mathbf{g}_x(.)$: This layer maps the original system state $\mathbf{x}_t$ to an embedding state representation $\mathbf{z}_t$. 
     It incorporates a \gls{nn} encoder $g_\phi\colon \mathbb{R}^D \to \mathbb{R}^{q-D}$ which is parameterized by $\phi$ and responsible for encoding $\mathbf{x}_t$ to an encoded state ${g_\phi(\mathbf{x}_t)}$.
     The final embedding state $\mathbf{z}_t$ is obtained by concatenating $\mathbf{x}_t$ with its encoded representation, formulated as:
        \begin{equation}\label{eq:state_encode}
            \mathbf{z}_t = \mathbf{g}_x(\mathbf{x}_t) = \begin{bmatrix} \mathbf{x}_t, {g_\phi}(\mathbf{x}_t) \end{bmatrix}^T.
        \end{equation}

    Since $\mathbf{x}_t$ is directly included in $\mathbf{z}_t$, the model cannot ignore the original state information. This structure ensures that $\mathbf{g}_x(.)$ learns a meaningful mapping from the original state space to the embedding space while preserving system dynamics, and eliminates the need for a separate decoder for state reconstruction.

    \item Control action embedding layer $\mathbf{g}_u(.)$: This layer maps the original control action $\mathbf{u}_t$ to the embedding space control action $\mathbf{w}_t$, ensuring that the control inputs align with the transformed embedding space. 
    We use \gls{nn} decoder $g_\mu\colon \mathbb{R}^{D'} \to \mathbb{R}^{q'}$ parameterized by $\mu$ such that $\mathbf{g}_u(\mathbf{u}_t) = {g}_{\mu}(\mathbf{u}_t)$.

    \item Koopman operator layers $\mathbf{K}_x$ and $\mathbf{K}_u$: The Koopman operator layers capture the linear state dynamics in the embedding space, allowing embedding state predictions. 
    \change{Fully connected feed-forward \gls{nn} layers are employed to parameterize the Koopman operator layers.}

    \item Control action decoding layer $\mathbf{g}^{-1}_u(.)$: This layer maps $\mathbf{w}_t$ back to the original control action space. It serves as the inverse function of $\mathbf{g}_u$, ensuring that control actions can be accurately reconstructed. Furthermore, $\rho$ is used to parameterize $\mathbf{g}^{-1}_u$ where ${g}_\rho \colon \mathbb{R}^{q'} \to \mathbb{R}^{D'}$ is a \gls{nn} decoder such that $\mathbf{g}_u^{-1}(\mathbf{u}_t) = {g}_{\rho}(\mathbf{u}_t)$. This is important, as the optimal control action is derived in the embedding space, and this mapping allows it to be projected in the original space.   

\end{enumerate}

Since the Koopman operator captures the linearized system dynamics in the embedding space, it enables future state predictions when the current system state and the corresponding control actions are known. 
This allows the model to iteratively predict system states over future consecutive time steps. 

To train the proposed Koopman-based model, we utilize a dataset generated by applying random control actions to given system states and recording the resulting next states. 
This dataset consists of recorded samples from multiple trajectories and $N_t$ number of steps for each trajectory.
A particular sample contains the original system states $\mathbf{x}_t$, applied control action $\mathbf{u}_t$, and the corresponding next states $\mathbf{x}_{t+1}$.
Using this data, we train the model parameters of the ${g}_\phi(.)$, ${g}_\mu(.)$, $\mathbf{K}_x$, $\mathbf{K}_u$, and ${g}_\rho(.)$ layers end-to-end.

The training process is guided by a
loss function that accounts for state evolution and control action reconstruction to ensure accurate long-term $N_p$ time steps predictions.
Given the dataset with sets of system states $\mathcal{X}_{k} \in \mathbb{R}^{N_t \times D}$ and control actions $\mathcal{U}_{k} \in \mathbb{R}^{N_t \times D'}$ where $ k = 0,1,...,N_p$, the model computes the sets of embedding space system states $\mathcal{Z}_{k} \in \mathbb{R}^{N_t \times q}$ and predicted embedding space system states set over $N_p$ time steps as $\hat{\mathcal{Z}}_{k} \in \mathbb{R}^{N_t \times q}$ where $k = 1,...,N_p$.
For the control actions also computes the embedding space control action set  $\mathcal{W}_{k} \in \mathbb{R}^{N_t \times q'}$ and decoded control action set $\hat{\mathcal{U}}_{k} \in \mathbb{R}^{N_t \times D'}$.
The loss function $L_{\text{MSE}}$ is formulated using \gls{mse} with three losses as: 
\begin{equation}\label{eq:loss_function}
\begin{split}
    L_{\text{MSE}}(\phi, \mu, \rho) = & 
    \textstyle
    \sum^{N_p}_{k} {M_e}(\mathcal{Z}_{k}, \hat{\mathcal{Z}}_k) + {M_e}(\mathcal{U}_k, \hat{\mathcal{U}}_k)  \\ & + 
    {M_e}(\mathbf{x}_k^T\mathbf{Q}\mathbf{x}_k , \mathbf{z}_k^T\hat{\mathbf{Q}}\mathbf{z}_k),
\end{split}
\end{equation}
where $M_e(\mathcal{Z}_{k}, \hat{\mathcal{Z}}_k)$ is the embedding state prediction loss~\cite{ma2022principles}, that captures the error between the predicted and actual embedding states over multiple time steps, and $M_e(\mathcal{U}_k, \hat{\mathcal{U}}_k)$ is the control action reconstruction loss, which ensures proper inverse mapping of control inputs from the embedding space.
The third loss 
aligns the quadratic cost in the embedding space with that of the original state space by minimizing ${M_e}(\mathbf{x}_k^T\mathbf{Q}\mathbf{x}_k , \mathbf{z}_k^T\hat{\mathbf{Q}}\mathbf{z}_k)$ where $\hat{\mathbf{Q}}  \in \mathbb{S}^q$ is embedding space control system design parameter.
By jointly optimizing these losses, the model effectively learns a structured embedding representation where system dynamics evolve linearly.
The loss function, which is computed in the embedding space, still has a direct impact on the accuracy of the state embedding because  $\mathbf{x}_t$  is explicitly part of $\mathbf{z}_t$ and ensures the good training of the state embedding layer $\mathbf{g}_x(.)$. 
Any error in predicting $\mathbf{z}_{t+1}$ inherently affects the prediction of $\mathbf{x}_{t+1}$, ensuring that the learnable part of $\mathbf{g}_x(\mathbf{x})$ is properly optimized by~\eqref{eq:loss_function}.

The trained Koopman model is then utilized in the inference phase to achieve the desired control objectives. 
During inference, trained ${g}_\phi(.)$, $\mathbf{K}_x$, $\mathbf{K}_u$, and ${g}_\rho(.)$ layers are used along with linear control method \gls{lqr} to predict states and plan control actions 
as shown in Fig.~\ref{fig:model_inference}.
%
%
To compute the control action using linear control method, the control subproblem in~\eqref{eq:control_sub_problem} is reformulated in the embedding space as,
\begin{subequations}  \label{eq:control_sub_problem_latent}
\begin{align}
\underset{  \mathbf{w}_t  }{\minimize} \label{subeq:lqr_cost1}
\textstyle
\frac{1}{T}\sum_{t=1}^{T} ( ({\mathbf{z}_t - \mathbf{z}_{0} } )^T \hat{\mathbf{Q}} (\mathbf{z}_t - \mathbf{z}_{0}) + \mathbf{{w}}_t^T \hat{\mathbf{B}} \mathbf{{w}}_t)   \\
\quad 
\text{s.t.} 
\quad \label{subeq:lqr_cost2}
\mathbf{z}_{t+1} = \mathbf{K}_{x}\mathbf{z}_t  + \mathbf{K}_{u} \mathbf{w}_{t}, \qquad\qquad\quad \forall t, 
\end{align}
\end{subequations}
where $\hat{\mathbf{Q}}  \in \mathbb{S}^q$ and $\hat{\mathbf{B}}  \in \mathbb{R}^{q' \times q'}$ are weighting matrices defined in the embedding space.
During training, the loss term ${M_e}(\mathbf{x}_k^T\mathbf{Q}\mathbf{x}_k , \mathbf{z}_k^T\hat{\mathbf{Q}}\mathbf{z}_k)$ encourages the learned embedding to preserve the quadratic regulation objective, such that, ${\mathbf{z}_t } ^T \hat{\mathbf{Q}} \mathbf{z}_t \approx {\mathbf{x}_t } ^T {\mathbf{Q}} \mathbf{x}_t$. 
Consequently, the embedding space objective provides an approximation to the original space quadratic regulation objective.
The desired embedding state is represented as $\mathbf{z}_{0} = \mathbf{g}_x(\mathbf{x}_{0})$, while
the constraint~\eqref{subeq:lqr_cost2} represents the learned linear embedding space dynamics.
%
%
Since the problem~\eqref{eq:control_sub_problem_latent} is with linear quadratic cost function and linear constraint, optimal embedding space control action can be derived using \gls{lqr}.
Therefore, optimal embedding space control action can be derived as,
\begin{equation}\label{eq:lqr}
    \mathbf{w}^*_t = - K_{\text{LQR}}(\mathbf{z}_t - \mathbf{z}_{0}),
\end{equation}
where $K_{\text{LQR}}$ is the feedback gain matrix that is derived from the solution of the Riccati equation~\cite{lancaster1995algebraic}.
Thereafter the original space control action can be found using ${g}_\rho(.)$ as,
\begin{equation}\label{eq:optimal_u}
    \mathbf{u}^*_t = {g}_\rho(\mathbf{w}_t^*).
\end{equation}

The proposed model can be applied under two distinct scenarios.
When the sensor is scheduled, the model processes received sensor data by mapping it into the embedding space using the $\mathbf{g}_x(.)$, calculating the optimal embedding space control action using \gls{lqr}, predicting the next state using the Koopman layers $\mathbf{K}_x$ and $\mathbf{K}_u$ and, mapping embedding space control action to original space optimal control action using $\mathbf{g}^{-1}_u(.)$.
When the sensor is not scheduled, the model computes the control actions based on the past system states by iteratively predicting future embedding space states using the Koopman layers.

Furthermore, the predicted system states can be used to plan a sequence of future control actions over a prediction horizon. 
Therefore, in our proposed solution, the controller computes optimal control inputs for a consecutive $N_c$ number of future time steps, sends them to the actuator each time, and caches them in the actuator. 
This mechanism provides resilience against \gls{ca} link communication failures, as the actuator can autonomously execute the cached control actions when connectivity is compromised.

\subsection{Scheduling algorithm based on Lyapunov Optimization}

In this section, we address the communication subproblem, which aims to minimize the number of \gls{sc} transmissions while maintaining effective control performance.
Lyapunov optimization is utilized since this is a time-averaged dynamic stochastic optimization problem.
Thereafter, the communication subproblem is formulated as,
%
%
\begin{equation}  \label{eq:comm_sub_problem}
\underset{ a_{t} , p_{\text{SC},t} }{\minimize}  \quad
\textstyle
\frac{\lambda}{T}\sum_{t=1}^{T} a_{t}   
\qquad 
\text{s.t.}
\quad 
\eqref{eq:c}\text{-}\eqref{eq:c5},
\end{equation}
including constraints related to communication reliability and prediction error constraints.

Since the optimal control action $\mathbf{u}_t^*$ is obtained by solving the control problem using the learned Koopman model, the corresponding state prediction error $E(.)$ depends on the last received system state $\mathbf{x}_{t-{\beta_t}}$, the \gls{aoi} $\beta_t$, and the planned control action.
However, deriving an analytical expression for the prediction error of the considered nonlinear control-non-affine system is generally intractable.
Therefore, we approximate the expected prediction error, as a function of $x_{t-\beta_t}$ and $\beta_t$ under the planned control action $\mathbf{u}_t^*$, using a data-driven surrogate.
This is motivated by existing probabilistic error bounds for Koopman-based prediction~\cite{nuske2023finite}, though our surrogate approximates the error only in expectation, not as a probabilistic guarantee.
Accordingly, the prediction error in~\eqref{eq:prediction_error_original} is approximated as,
\begin{equation}\label{eq:prediction_error}
    E(\Tilde{\mathbf{x}}_t) \approx (1 - a_t) \mathcal{E}(\mathbf{x}_{t-{\beta_t}}, \beta_t \mid \mathbf{u}^*_t ), 
\end{equation}
where $\mathcal{E}(\cdot)$ denotes a learned approximation of the expected state prediction error \change{under the fixed control policy in~\eqref{eq:optimal_u}, which determines the planned control action $\mathbf{u}^*_t$.}
%
%
%
Thereafter, we find the closed-form approximation for the prediction error function $\mathcal{E}(.)$ by using a least squares polynomial approximation, which is a data-driven approach.
The polynomial degree is selected based on the one that yields the minimum difference between the actual prediction error $E(.)$ and the approximated prediction error $\mathcal{E}(.)$.
Here, assuming a second-degree polynomial approximation with coefficients  $\boldsymbol{\alpha} = [ \alpha_i ]_{i=\{1,...,5\}}$, the approximated prediction error can be represented as,
\change{\begin{equation}\label{eq:polynomial_approx_degree2}
   \mathcal{E}(\mathbf{x}_{t-{\beta_t}}, \beta_t \mid \mathbf{u}^*_t ) = { \boldsymbol{\alpha} }^T [ \| \mathbf{x}_{t} \|, \beta_{t}, \| \mathbf{x}_{t} \|^2, \beta_{t}^2, \| \mathbf{x}_{t} \|\beta_{t} ].   
\end{equation}}

In order to capture the evolution of a number of \gls{sc} transmissions over time by using virtual queues, the problem objective is reformulated as minimizing the expected number of \gls{sc} transmissions at each time step.
Following that, the reformulated problem is represented as,
\begin{subequations} \label{eq:exp_trans_2}
\begin{align}
\underset{ a_{t},p_{\text{SC},t}, \Gamma_{t} }{\minimize} &\quad
\mathbb{E}[\Gamma_{t}] \label{subeq:exp_trans2_1} \\
\quad 
\text{s.t.}
\label{subeq:expected_transmission2}
&\quad
a_{t} \in [0,1],  \qquad \forall t, \\
& \quad \label{subeq:expected_transmission3}
(1-a_t)\mathcal{E}(\mathbf{x}_{t-\beta_t},\beta_t | \mathbf{u}_t^*) \leq \delta, \qquad \forall t, \\
&\quad \label{subeq:exp_trans2_2}
a_{t} \leq \Gamma_t, \quad\qquad \forall t, \\
&\quad \label{subeq:exp_trans2_3}
0 \leq \Gamma_t \leq 1, \quad\qquad \forall t, \\
& \quad
\eqref{eq:c}\text{-}\eqref{eq:c7},
\end{align}
\end{subequations}
where $\Gamma$ is the auxiliary variable for defining an upper bound for $a_t$. 
The constraint~\eqref{subeq:expected_transmission2} is used to relax the scheduling decision by bounding between 0 and 1 and the constraint~\eqref{subeq:exp_trans2_3} is introduced to define the upper and lower bounds of the auxilary variable considering bounds of $a_t$.
The problem~\eqref{eq:exp_trans_2} is equivalent to the problem~\eqref{eq:comm_sub_problem} and an optimal solution can be derived to the~\eqref{eq:comm_sub_problem} by solving problem~\eqref{eq:exp_trans_2}. 

A virtual queue is introduced to represent the number of transmissions at each time, and  its corresponding dynamics are represented by,
\begin{equation}\label{eq:virtual_queue}
    Q_{a,t+1} = \max\{Q_{a,t} - \Gamma_t , 0\} + a_{t}, 
\end{equation}
where $Q_{a,0} = 0$ and $a_{t}$ is optimized at each time $t$. 
We consider $\Gamma_t$ as the upper bound for scheduling decisions and $a_t$ as the arrival rate for this virtual queue.
By ensuring the stability of the virtual queue, the constraint~\eqref{subeq:exp_trans2_2} can be satisfied because the lower bound of constraint~\eqref{eq:virtual_queue} is the arrival rate of the virtual queue, while the upper bound of constraint~\eqref{eq:virtual_queue} is the service rate of the virtual queue.

Thereafter Lyapunov optimization is used to solve the problem~\eqref{eq:exp_trans_2}. 
The Lyapunov function captures the system's current state regarding battery power $p_{b,t}$, \gls{aoi} $\beta_t$, and scheduling decisions $Q_{a,t}$. 
Minimizing the Lyapunov drift-plus-penalty ensures that the system remains stable while optimizing transmission decisions.
Therefore, the Lyapunov function is defined as,
\begin{equation}\label{eq:lyapunov_function}
    L(Q_t) = \frac{1}{2} (p_{b,t}^2 + \beta_{t-1}^2 + Q_{a,t}^2 ),
\end{equation}
and then the Lyapunov drift is formulated as,
\begin{equation}\label{eq:lyapunov_drift}
\begin{split}
    \Delta L=&  L(Q_{t+1}) - L(Q_t) \\
    =& \frac{1}{2}[1 - 2p_{b,t}(a_{t} p_{\text{SC},t} + p_{s,t} ) +2\beta_{t-1}(1-a_t)  \\  
     & +2Q_{a,t}(a_{t} -\Gamma_t) +(a_{t} p_{\text{SC},t}
     +p_{s,t})^2 - 2a_{t}\beta^2_{t-1}  \\ &
     +a_{t}^2\beta^2_{t-1} 
     +(a_{t} -\Gamma_t)^2 (p_{b,t}^2 + \beta_{t-1}^2 + Q_{a,t+1}^2) ].
\end{split}
\end{equation}
Afterward, drift-plus-penalty is formulated as $ \mathbb{E} [\Delta L] + V \mathbb{E}[\Gamma_t]$ where $V \geq 0$ is nonnegative weight that affects a performance tradeoff.
$\mathbb{E}[.]$ provides the expected value of a given variable. 
We can consider square terms constants and formulate the above drift-plus-penalty equation as the following inequality.
%
%
\begin{multline}\label{eq:lyapunov_drift_plus_penalty}
\mathbb{E}[\Delta L] + V \mathbb{E}[\Gamma_t] 
\leq  B + \mathbb{E}[V \Gamma_t + Q_{a,t}(a_{t} -\Gamma_t) \\
- \quad p_{b,t}(a_{t} p_{\text{SC},t} + p_{s,t} ) +\beta_{t-1}(1-a_t)].   
\end{multline}
%
Henceforth, we omit the constant $B$ in~\eqref{eq:lyapunov_drift_plus_penalty} since it has no impact on the system performance in the Lyapunov optimization.
Therefore, an optimal solution to the problem~\eqref{eq:exp_trans_2} is derived by minimizing the upper-bound of~\eqref{eq:lyapunov_drift_plus_penalty} at each time $t$ as,
\begin{subequations}\label{eq:final_problem}
\begin{align}
\underset{ a_{t},p_{\text{SC},t}, \Gamma_{t} }{\minimize} &\quad
V \Gamma_t + Q_{a,t}(a_{t} -\Gamma_t) \\
& \quad -  p_{b,t}(a_{t} p_{\text{SC},t} + p_{s,t} ) +\beta_{t-1}(1-a_t) \nonumber \\
\quad 
\text{s.t.}
&\quad 
\eqref{subeq:expected_transmission2}\text{-}\eqref{subeq:exp_trans2_3},\eqref{eq:c}\text{-}\eqref{eq:c7}.
\end{align}
\end{subequations}

Note that except objective,~\eqref{eq:c4} and~\eqref{subeq:expected_transmission3}, the other constraints are linear. 
The objective and~\eqref{eq:c4} has $a_{t}p_{\text{SC},t}$ term which make it non-convex.
In order to relax the objective into convex function we use McCormick envelopes~\cite{mccormick1976computability}.
Since $a_t$ and $p_{\text{SC},t}$ has bounds, we introduce $a_t p_{\text{SC},t} = \zeta_t$ using convex relation and consider McCormick envelopes.
Thereafter optimization problem is reformulated as,
\begin{subequations}\label{eq:final_convex_problem}
\begin{align}
\underset{ a_{t},p_{\text{SC},t}, \zeta_t, \Gamma_{t} }{\minimize} &\quad
V \Gamma_t + Q_{a,t}(a_{t} -\Gamma_t) - p_{b,t}(\zeta_t + p_{s,t} ) \\
&  \quad +\beta_{t-1}(1-a_t) \\
\quad 
\text{s.t.}
&\quad \label{subeq:aux_variable_ap1}
\change{ \zeta_t \geq p_{\text{SC},t} + (P_{\text{max}} a_{t}) - P_{\text{max}} }, \qquad \forall t,\\
 &\quad \label{subeq:aux_variable_ap3}
\change{ \zeta_t \geq 0, ~
 \zeta_t \leq P_{\text{max}} a_{t}, ~~
 \zeta_t \leq p_{\text{SC},t}} \quad \forall t,\\
&\quad
\label{subeq:ap_constraint}
\change{ a_t\gamma_{0} \leq \frac{p_{\text{SC},t} |h_{i,t}|^{2}}{N_{0} \omega},} \qquad \forall t,\\
&\quad
p_{\text{b},t+1} = [p_{\text{b},t} - \zeta_t - p_{\text{s},t} ]^+, \qquad\forall t, \\
&\quad
\eqref{subeq:expected_transmission2}\text{-}\eqref{subeq:exp_trans2_3},\eqref{eq:c1}\text{-}\eqref{eq:c3}, \eqref{eq:c6},\eqref{eq:c7}.
\end{align}
\end{subequations}
\change{
In this study, the statistical distribution of the wireless channel coefficient $h_{i,t}$ is assumed to be characterized in advance using channel measurements collected over a sufficiently long observation period under representative operating conditions. 
The estimated channel statistics are assumed to remain approximately stationary over the scheduling horizon and are used to evaluate the expected values required by the Lyapunov optimization framework.
Furthermore, by substituting~\eqref{eq:aoi} into~\eqref{subeq:expected_transmission3}, the expression can be written in the form $(c_1 a_t^3 + c_2 a_t^2 +c_3 a_t + c_4 ) \leq 0$, where $c_1$, $c_2$ and $c_3$ are the coefficients of $a_t^3$, $a_t^2$ and $a_t$, respectively, and $c_4$ is a constant term. 
The values of $c_1$, $c_2$ and $c_3$ are obtained by simplifying the corresponding coefficient terms in \eqref{eq:polynomial_approx_degree2}.
The convexity of this polynomial constraint depends on the signs of its coefficients over the feasible domain $a_t\in[0,1]$. 
When $c_1\geq 0$ and $c_2\geq 0$, the constraint is convex over this domain.
Otherwise, a relaxation is considered to obtain a more tractable constraint.
Specifically, when $c_1 < 0$ and $c_2 < 0$, the constraint is relaxed to $(c_1+c_2+c_3)a_t+c_4\leq 0$.
When $c_1 \geq 0$ and $c_2 < 0$, the relaxed constraint is expressed as $c_1a_t^3+(c_1+c_3)a_t+c_4\leq 0$. 
Similarly, when $c_1 < 0$ and $c_2 \geq 0$, the constraint is relaxed to $c_2 a_t^2+(c_1+c_3)a_t+c_4 \leq 0$. 
These formulations exploit the bounded domain of $a_t$ to simplify the original polynomial constraint.
Since now all the constraints are convex, we solve the problem as convex optimization problem and get the optimal solutions for relaxed problem $a_t^\mathrm{rel}$, $p_{{\text{SC}},t}^{\text{rel}}$.}

\change{
After solving the relaxed optimization problem, a feasibility check is performed to project the relaxed solutions onto the original feasible domain.
Since the optimization problem involves a binary scheduling decision $a_t \in \{0,1 \}$, the relaxed solution $a_{t}^\mathrm{rel} \in [0,1]$ must be mapped to a feasible binary decision. 
To this end, both binary values, $a_t=0$ and $a_t=1$, are evaluated against the original, non-relaxed constraints. 
The feasible set is defined as
$\mathcal{A}_t =
\{
a_t\in \{0,1 \}: \eqref{eq:c}, \eqref{eq:c2}, \eqref{eq:c4},\eqref{eq:c5} \}$.
The feasible binary decision closest to the relaxed solution is selected as
$a_t^*=
\arg\min_{a_t\in\mathcal{A}t}
\left(a_t-a_{t}^\mathrm{rel}\right)^2$.
If neither binary candidate satisfies the specified constraints, no feasible decision can be recovered and therefore consider $a_t^* = 0$.
Thereafter the transmission power $p_{{\text{SC}},t}^{\text{rel}}$ is projected onto its feasible domain based on the selected binary decision. 
If $a_t^* = 0$, the transmission power is set to $p_{{\text{SC}},t}^* = 0$. Otherwise, the power is adjusted to satisfy the minimum transmission power requirement as $p_{{\text{SC}},t}^* = \max\{p_{{\text{SC}},t}^{\text{rel}}, (\gamma_{0}N_{0} \omega / |h_{i,t}|^2) \}$.
The resulting power is then checked against the original power-related constraints in \eqref{eq:c}, \eqref{eq:c1}, and \eqref{eq:c4}. 
If the resulting transmission decision and power satisfy all original constraints simultaneously, the solution is accepted.  
Otherwise, consider $a_t^* = 0$ and $p_{\mathrm{SC},t}^*=0$, provided that this alternative satisfies the original constraints. 
This procedure ensures that the final solution is accepted only after its feasibility has been verified against the original, non-relaxed constraints.}

\section{Results}\label{sec:5}

To validate our theoretical approach, in this section we provide numerical results using two experimental setups: the control-affine cartpole system~\cite{florian2007correct} and the nonlinear control-non-affine double pendulum setting, which is connected by a spring~\cite{karimi2009decentralized}.
%

For the cartpole system, the state is defined as $\mathbf{x}_t = [y_1,\dot{y}_1, y_2,\dot{y}_2]$, where $y_1, y_2, \dot{y_1} $ and $ \dot{y_2}$ represents the cart position, cart velocity, pole angle and pole angular velocity, respectively. 
The control input is given by $\mathbf{u}_t = u$, where $u$ denotes the force applied to the cart.
Furthermore, the cartpole dynamics are given by,
\begin{align}\label{eq:cartpole}
\ddot{y}_2 = &\frac{g' \sin{y}_2 + \cos{y}_2 \left( \frac{-u - m_p l \dot{y}^2_2 \sin{y_2}}{m_c + m_p} \right)}{l \left( \frac{4}{3} - \frac{m_p \cos^2{y_2}}{m_c + m_p} \right)}, \\
\ddot{y}_1 = &\frac{u + m_p l (\dot{y}^2_2 \sin{y_2} - \ddot{y}_2 \cos{y_2})}{m_c + m_p}
\end{align}
where $g'$ denotes the gravity, $l$ represents the length of the pole.
The masses of the pole and the cart is represented by $m_p$ and $m_c$, respectively.

In the double pendulum system, the state is described by $\mathbf{x}_t = [\theta_1, \dot\theta_1, \theta_2, \dot\theta_2]$ where $\theta_i$ and $\dot\theta_i$ are angle from vertical axis and angular velocity of pendulum $i \in \{1,2\}$. 
The torque applied to each of the pendulums $\mathbf{u}_t = [u_1, u_2]$ is the control action.
Hence, the system dynamics are represented as,
\begin{align}
    \frac{d \theta_i}{dt} = &\dot\theta_i,  \qquad i \in \{1,2\}, \\
    \frac{d \dot\theta_1}{dt} =& \left( \frac{m_1 g' s}{j_1} - \frac{k' s^2}{4 j_1}\right) \sin({\theta_1}) + \frac{k' s}{2 j_1}(l' - b)\\ \nonumber &+ \frac{h'(u_1)}{j_1} + \frac{k' s^2}{4 j_1}\sin(\theta_2),\\
    \frac{d \dot\theta_2}{dt} =& \left( \frac{m_2 g' s}{j_2} + \frac{k' s^2}{4 j_2}\right) \sin({\theta_2}) - \frac{k' s}{2 j_2}(l' - b) \\ \nonumber &+ \frac{h'(u_2)}{j_2} + \frac{k' s^2}{4 j_2}\sin(\theta_1),
\end{align} 
where $m_1$ and $m_2$ are masses of each pendulum, $j_1 $ and $j_2$ are the moments of inertia, $l'$ is the spring length, $b $ is distance between two pendulums, $k'$ is spring constant, $g' $ is gravity and $s $ is the pendulum height.
%
%
%
%
%
%
%
For this inverted pendulum scenario, we consider two nonlinear control input models: $h'({u}_i) = \tanh({u}_i)$ and $h'({u}_i) = {u}_i - \frac{1}{3}{u}_i^3$, where ${u}_i$ denotes the control action applied to pendulum $i$, with $i \in \{1,2\}$. 
Furthermore, the Table~\ref{tab:simulation_par} shows the default parameter values used in simulations.

\begin{table}[!t]
    \centering
    \caption{
    \change{Simulation parameter values}}
    \label{tab:simulation_par}
    \begin{tabular}{cc p{1pt} cc}
        \cmidrule{1-2} \cmidrule{4-5}
        \textbf{Parameter}& \textbf{Value} && \textbf{Parameter}& \textbf{Value} \\
        \cmidrule{1-2} \cmidrule{4-5}
         $\mathbf{x}_0$ & $[0,0,0,0]$  && $\lambda $ & $ 1$  \\       
         $\mathbf{Q} $ & $ \operatorname{diag} (20, 0.01, 5, 0.01)$ && $\kappa  $ & $ 10$ \\                          
         $ \mathbf{B}  $ & $ 0.001\mathbf{I}$ && $\delta $ & $ 0.05$ \\ 
         $N_c $ & $ 10$ && $\omega $ & $ 20$~MHz   \\ 
         $N_p $  &  $15$ && $\gamma_0 $ & $ 10$\,dB \\ 
         $V $ & $ 1000$  && $P_{\text{max}}$  & $ 0.5~\text{W} $ \\ 
         $N_0 $ & $ -174~\text{dBmHz}^{-1}$  && $p_{b,0}$  & $ 50~\text{W} $ \\
         $f_c $ & $ 6~\text{GHz}$  && $\varrho $ & $ 2$ \\
         $c$  & $ 3\times 10^{8}~\text{ms}^{-1} $  && $T$  & $ 1000 $ \\
         $m_c$ & $1$~kg && $m_p$ & $0.1$~kg \\
         $l$ & $0.5$~m  && $s $ & $ 0.5$~m \\
         $m_1$ & $1$~kg  && $k' $ & $2~\text{Nm}^{-1}$ \\       
         $m_2$ & $1$~kg && $b$ & $ 0.4$~m  \\       
         $j_1$ & $1$~kg && $l'$ & $ 0.5$~m \\ 
         $j_2$ & $1$~kg &&  $g' $ & $ 10~\text{ms}^{-2}$ \\  
         \cmidrule{1-2} \cmidrule{4-5}
    \end{tabular}
\end{table}

\subsection{Model training}

The control system simulations were developed using Python to facilitate the generation of training data for the Koopman operator-based model. 
In data generation, random control actions were applied to various system states, and the corresponding next states were computed. 
To construct the dataset, this process was repeated across over $50\,000$ trajectories, each with $15$ timesteps.
\change{The simulation time step was set to $0.01\,\mathrm{s}$.}

Deep Koopman model is implemented in Python using the PyTorch framework~\cite{imambi2021pytorch}.
The model parameters, including ${g}_\phi(.)$, ${g}_\mu(.)$, $\mathbf{K}_x$, $\mathbf{K}_u$, and ${g}_\rho(.)$, are jointly optimized by minimizing the loss function defined in~\eqref{eq:loss_function} using the generated dataset. 
We use the Adam optimizer~\cite{jais2019adam} with a batch size of $10^{3}$, and a learning rate of $10^{-3}$.
The model architecture consists of \gls{nn} modules as represents in Table~\ref{tab:Model_simu_para}, each implemented as a fully connected feedforward network.

\begin{table}[!t]
\caption{
 \gls{nn}-related parameters: The sizes of input, hidden, and output layers followed by the activation function.}
\centering
\label{tab:Model_simu_para}
\begin{tabular}{ lc }
\toprule
\multicolumn{1}{c}{\textbf{Layer}} & \textbf{Parameter values} \\
\midrule
{State embedding layer} & (4, 128, 128, 128, 20, ReLU) \\
{Control action embedding layer} & (2, 128, 128, 128, 2, ReLU) \\ 
{Koopman operator layer $\mathbf{K}_x$} & (24,24) \\ 
{Koopman operator layer $\mathbf{K}_u$} & (2,24) \\ 
{Control action decoding layer} & (2, 128, 128, 128, 2, ReLU) \\ 
\bottomrule
\end{tabular}
\end{table}

To model the prediction error function ($\mathcal{E}$), we collected $10^{5}$ prediction error values from the Koopman model for given values of $\mathbf{x}_t$ and $\beta$, with $\beta$ limited to a maximum of $30$, and the initial $\mathbf{x}_t$ randomly selected. 
Thereafter, a linear regression model is subsequently trained on these samples to estimate prediction error coefficients $\boldsymbol{\alpha}$. 
%
The communication channel was modeled as a Rician fading channel and $p_i$ is calculated by scheduling algorithm.
The performance of the proposed model is evaluated under varying $\gamma_0$ with different $\kappa$ values.

As for comparing our Koopman model's performance with the existing literature, we consider Koopman models in~\cite{shi2022deep}, \textbf{\gls{dkuc} model}, which considers embedded space control action as the same as the original space control action, and \textbf{\gls{dkac} model}, which considers control systems as control-affine systems.
To empirically validate the impact of decoupling the state and control action observables, we compare against the, \textbf{\gls{dkn} model}, which employs a generic Koopman formulation that does not explicitly decouple state and control action observables.
In addition, we introduce a \gls{nn} based baseline~\cite{8404894} (\textbf{NN+MPC}) that learns the system dynamics and computes control actions using \gls{mpc}, serving as a representative nonlinear control approach.
Also, to evaluate the effectiveness of the proposed scheduling algorithm, we introduce a baseline called \textbf{Koopman+AoI}, that combines the proposed Koopman model with an \gls{aoi}-based scheduling policy.
In this baseline, the \gls{sc} link is scheduled whenever the \gls{aoi} exceeds a predefined threshold.
\change{
Furthermore, to evaluate the performance of critic \gls{nn} based nonlinear control combined with event-triggered communication scheduling, we implement an additional baseline, referred to as \textbf{EIC}~\cite{zhong2025decentralized}.
This baseline employs an identifier neural network to approximate the system dynamics and a critic neural network to learn the value function, which is subsequently used to derive the control actions. 
The \gls{sc} link is scheduled using an event-triggered mechanism based on the deviation between the current system state and the most recently transmitted state. 
A new \gls{sc} transmission is triggered when this deviation exceeds a predefined threshold.}

Furthermore, To evaluate the benefits of planning control actions over multiple time steps, we compare the proposed solution with two baseline scenarios: B1 and B2.
During \gls{ca} link failures no control is applied with B1 while the most recently received control action is reused with B2.
For a fair comparison, we have used our scheduling algorithm in sensor scheduling in the baselines.
Note that we have conducted an ablation study to evaluate how training data size, prediction horizon $N_p$, and embedding space dimensions of state and control action ($q$ and $q'$) influence performance. Detailed information are documented in the Supplementary Document.

\subsection{Performance evaluation}

\subsubsection{Accuracy of Polynomial approximation error}

\begin{figure}
    \centering
    \includegraphics[width=1\linewidth]{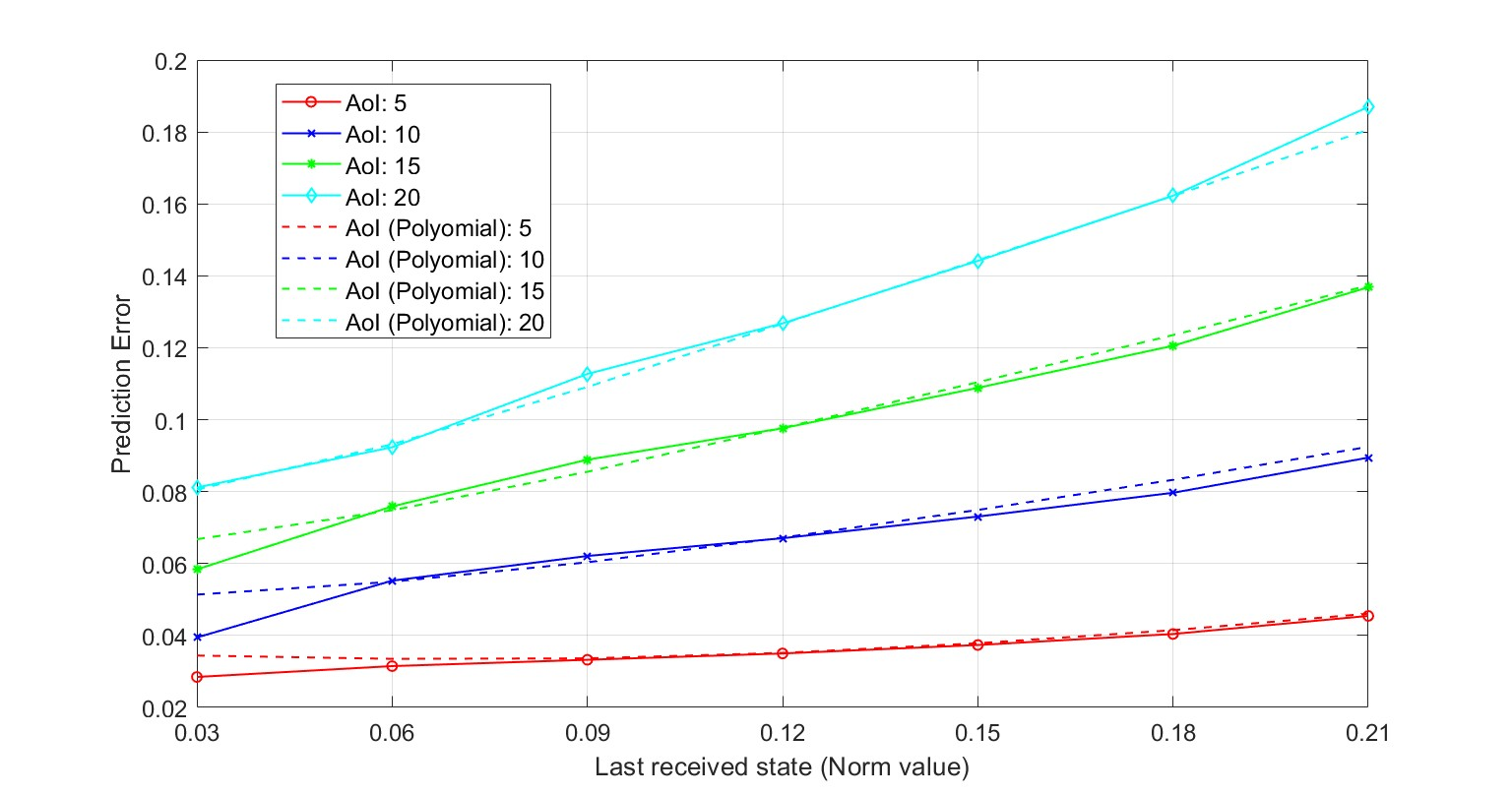}
    \caption{Comparison between polynomial approximated error and actual prediction error using a degree 2 approximation.}
    \label{fig:poly_error_vs_real_error}
\end{figure}

Evaluating the state prediction accuracy of the proposed system is essential, especially in scenarios where successive \gls{sc} transmissions are missing, leading to an increased \gls{aoi}.
In our approach, the state prediction error $E(.)$ is approximated using~\eqref{eq:polynomial_approx_degree2} at the sensor.
To determine the appropriate degree for the polynomial approximation, we first analyze the absolute value of the difference between the actual prediction error and its polynomial approximation, expressed as $|E(.) - \mathcal{E}(.)|$, across various polynomial degrees ($1, 2$, and $3$).
Note that the corresponding results are provided in the supplementary document due to space constraints.
Here, double pendulum is considered as the control system and analysis is performed considering different \gls{aoi} values ranging from $1$ to $30$ and randomly selected last received state $\mathbf{x}_t$.
According to the results, a degree $2$ polynomial provides the most accurate approximation, and therefore it is selected as the polynomial degree.

For further evaluation, we analyze the actual prediction error and approximated prediction error separately for degree 2 polynomial. 
Therefore, Fig.~\ref {fig:poly_error_vs_real_error} illustrates the prediction error, which is calculated using the polynomial approximation $\mathcal{E}(.)$ and the real prediction error $E(.)$ for different \gls{aoi} $(5, 10, 15,$ and $20)$ values.
The results indicate that the prediction error generally increases with higher \gls{aoi}. 
This behavior is expected because a higher \gls{aoi} implies that the model relies on increasingly outdated information, making accurate state estimation more difficult.
However, the difference between the actual and approximated prediction error is significantly low and therefore it indicates that the linear approximation is capable of accurately model the behavior of prediction error across the full state range.

\subsubsection{Prediction Error}\label{subsub:pred_error}

\begin{figure} 
    \centering
    \includegraphics[width=1.0\linewidth]{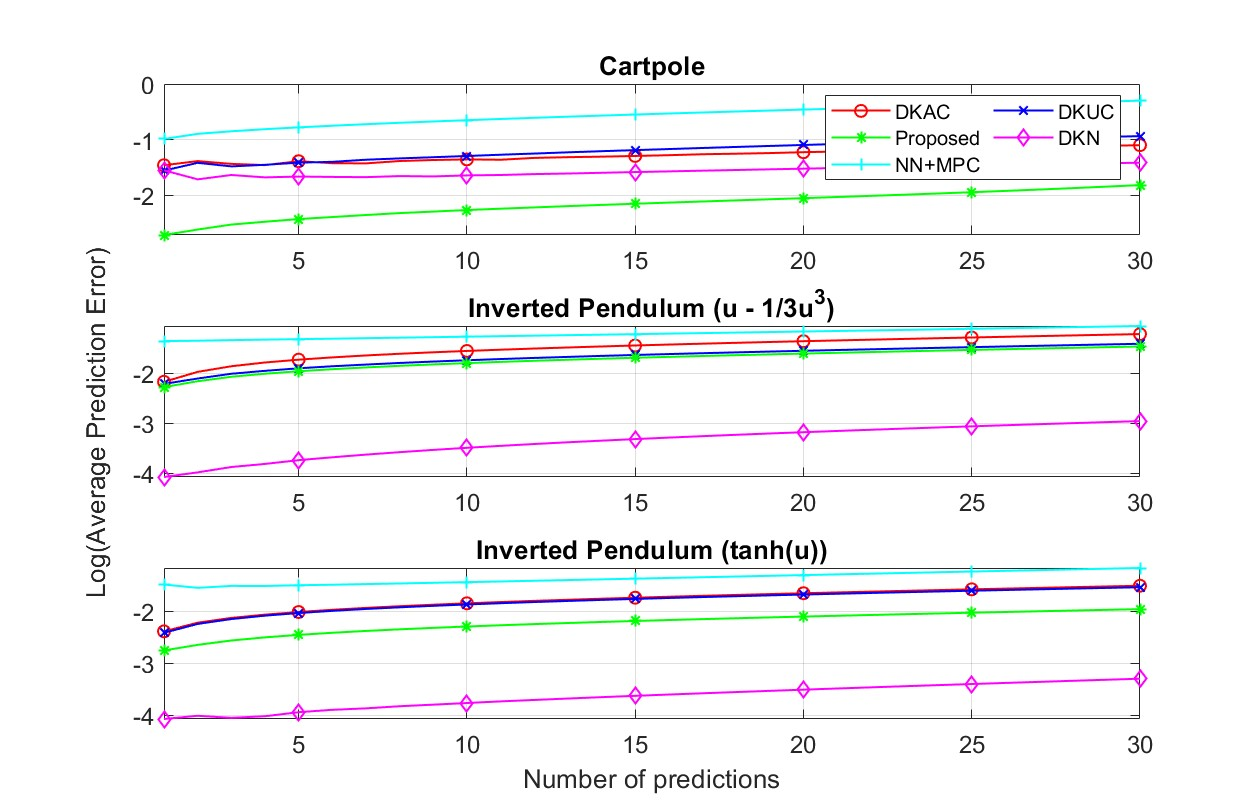}
    \caption{Prediction accuracy comparison of all approaches.}
    \label{fig:test_performance}
\end{figure}

This work studies control systems with unknown state dynamics, where the dynamics must be learned from data.
\change{Since EIC uses the same identification NN as NN+MPC, the test performance of the NN+MPC model is used to represent the identification performance of both methods.} 
Except for the baseline NN+MPC, all other methods learn the system dynamics using Koopman-based models. 
This section evaluates and compares the multi-step prediction performance of the proposed method against these baseline approaches.
Fig.~\ref{fig:test_performance} illustrates the average prediction error for consecutive multi-step predictions across different control systems, including the cart-pole and inverted pendulum environments. The prediction error is computed as $|| \mathbf{x}_t - \hat{\mathbf{x}}_t ||$.

Across all considered scenarios, the proposed method consistently achieves lower average prediction error than \gls{dkac}, \gls{dkuc}, and the NN+MPC model, demonstrating long-horizon prediction accuracy and improved robustness to error accumulation in recursive predictions.
For the inverted pendulum systems, the \gls{dkn} method demonstrates relatively strong predictive performance among the other baselines and proposed method.
This behavior can be attributed to its more general Koopman formulation, which consider generic nonlinear control-non-affine systems. 
However, the primary objective of this comparison is to empirically determine whether the proposed decoupled state and control action observables provide prediction accuracy comparable to that achieved by the generic Koopman formulation used in \gls{dkn}.
The results show that the proposed method not only outperforms other Koopman-based baselines but also performs competitively with \gls{dkn}, remaining within an acceptable error margin ($\approx 0.02$).

In contrast, the NN+MPC method exhibits significantly higher prediction errors. 
This observation is consistent with existing literature, which suggests that learning unknown system dynamics using NN-based models typically requires substantially larger datasets to achieve stable and accurate predictions. 
With limited training samples, NN+MPC and EIC methods struggle to generalize effectively, leading to degraded multi-step prediction performance.
Overall, these results demonstrate that the proposed method provides a favorable trade-off between model validity and prediction accuracy. 
The proposed approach consistently attains improved predictive performance, making it well suited for learning and predicting unknown nonlinear control system dynamics.

\subsubsection{Control performance}

\begin{figure}[t]
    \centering
    \includegraphics[width=1.0\linewidth]{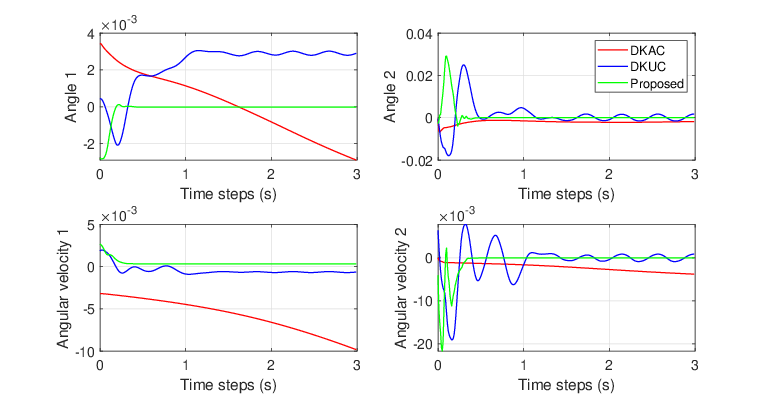}
    \caption{State values in inverted pendulum control system when state available each time, comparing the proposed model with the baselines.}
    \label{fig:state_trajectories}
\end{figure}
\begin{figure}[t]
    \centering
    \includegraphics[width=1.0\linewidth]{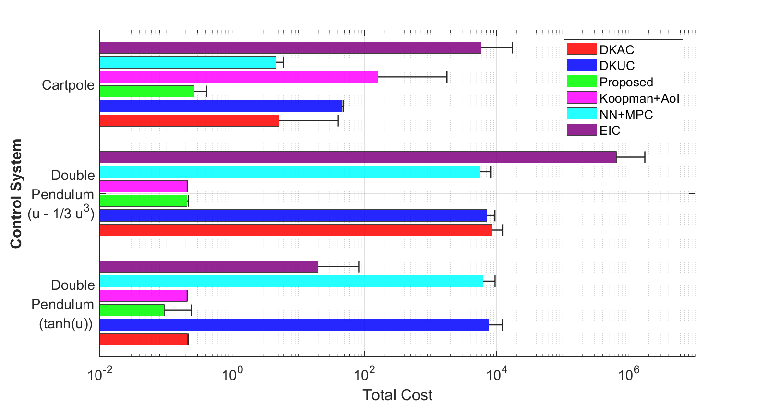}
    \caption{\change{Total cost in~\eqref{eq:mainProblem} across different control systems, comparing the proposed model with the baselines.}}
    \label{fig:total_cost}
\end{figure}
%
%

To demonstrate the effectiveness of the proposed method, we present the state trajectories of the inverted pendulum system over $1000$ timesteps
under the condition where $\Tilde{\mathbf{x}}_t = \mathbf{x}_t$, and compare the results with baseline methods, as shown in Fig.~\ref{fig:state_trajectories}.
\change{The NN+MPC and EIC models are not included, as they were unable to achieve satisfactory closed-loop control performance for this system.}
Furthermore, \gls{dkn} model is also incapable of controlling the system due to limitations in decoding the control actions to original space.
The results indicate that the proposed method maintains the system state closer to the desired state than the baseline approaches, demonstrating the effectiveness of proposed approach.


Subsequently, we compare the proposed method with the baseline approaches when integrated with the scheduling algorithm.
\change{Fig.\,\ref{fig:total_cost} illustrates the total cost defined in~\eqref{eq:mainProblem} for each control system, comparing the proposed method with five baselines, \gls{dkac}, \gls{dkuc}, Koopman+AoI, NN+MPC and EIC.
As observed from the results, for the double pendulum scenario with the nonlinear control input $\tanh(u_i)$, the proposed method, Koopman+AoI and \gls{dkac}, achieve control performance with relatively low costs $0.0954, 0.2084$ and $0.2165$, respectively.}
This suggests that these baselines can effectively approximate the required control actions when the input  is constrained to the bounded interval $(-1, 1)$, by the $\tanh(.)$ function.
\change{For the cartpole system, the proposed method achieves a lower total cost than all five baseline approaches.
In contrast, the Koopman+AoI method exhibits poorer closed-loop control performance in the cart-pole system, as outdated state information can increase prediction errors and consequently degrade control performance.
The NN+MPC, EIC, \gls{dkac}, and \gls{dkuc} methods also incur significantly higher control costs, indicating their limited ability to maintain satisfactory control performance under the considered conditions.}

Notably, in the more challenging double pendulum setting,
\change{only the proposed method and Koopman+AoI method achieve relatively low total costs of $0.2061$ and $0.2077$, respectively.
Since the total cost is defined as a combination of the average control cost and the average number of transmissions, it is important to examine these two costs separately.
Regarding the average number of scheduled \gls{sc} links, the proposed method achieves a lower value of $0.1947$, compared with $0.2$ for the Koopman+AoI, indicating reduced communication resource usage. 
Although the proposed method incurs a slightly higher average control cost of $0.0115$, compared with $0.0078$ for Koopman+AoI, it achieves a favorable trade-off between control performance and communication efficiency by reducing the number of scheduled \gls{sc} links.}
\change{
In contrast, the total costs for \gls{dkac}, \gls{dkuc}, \gls{nn}+MPC and EIC are $8524.61$, $7148.71$, $5645.73$ and $646723$ respectively.
Compared with Koopman+AoI and the \gls{dkuc} baseline, the proposed method reduces the total cost by approximately $0.77\%$ and $99.99\%$, respectively. 
These substantial differences highlight the limitations of the \gls{dkac}, \gls{dkuc}, \gls{nn}+MPC, and EIC baselines in handling the control-non-affine dynamics of the inverted-pendulum system effectively}
Overall, 
these results demonstrate that the proposed model consistently achieves lower values for the total cost across a wide range of control scenarios, outperforming the baseline methods for both control-affine and control-non-affine nonlinear systems.

\subsubsection{Planning control actions when consecutive \gls{ca} link failures}

\begin{figure}[t]
    \centering
    \includegraphics[width=1\linewidth]
    {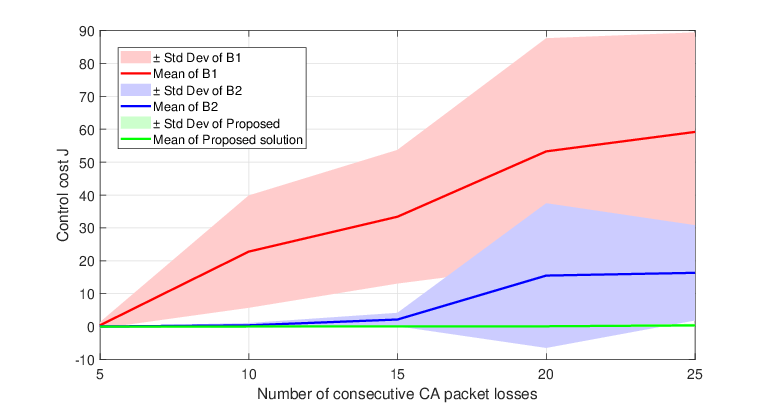}
    \caption{\change{Mean and standard deviation of control cost in~\eqref{eq:our_stabilitycost} over consecutive \gls{ca} link failures, comparing the proposed model with the baselines.}}
    \label{fig:consecutive_ca_failure}
\end{figure}

To evaluate the benefits of planning control actions for future consecutive timesteps, we analyzed the control cost ($\frac{1}{T}\sum_{t=0}^{T} J_t$) under scenarios involving consecutive \gls{ca} link failures using three approaches: the proposed method, and two baseline methods B1 and B2.
In this experiment, we considered inverted pendulum setting where $h'(.) =\tanh(.)$, $N_c = 25$, $T = 200$ and results are averaged over $100$ simulations.
The objective was to assess how well each method maintains control cost in the scenarios of increasing communication failures in \gls{ca} link.

As shown in Fig.~\ref{fig:consecutive_ca_failure}, the control cost increases significantly for B1 as the number of consecutive \gls{ca} failures increases. 
This is expected, as B1 does not apply control action when a \gls{ca} link failure occurs, leading the system to drift further from its stability point. 
B2 method, which reuses the last received control action during \gls{ca} link failures, performs better than B1.
However, as the number of consecutive failures increases ($15$ to $20$), its control cost also rises (from $2.1523$ to $15.5103$), and the system's performance deteriorates.
This suggests that using outdated control actions is not sufficient to maintain control performance under large number of consecutive \gls{ca} link failures.
In contrast, the proposed method demonstrates consistently low control costs across all levels of consecutive \gls{ca} link failures. 
The narrow standard deviation indicates stable and reliable performance. 
This confirms that by planning control actions over future time steps, the system can effectively mitigate the impact of communication failures, enabling the system to achieve lower values of the control cost.
In conclusion, the results clearly show that the proposed approach significantly outperforms both baseline methods in scenarios with consecutive \gls{ca} link failures.

\subsubsection{Closed loop distribution shift}\label{subsub:closed_loop_distr}

\begin{figure}[t]
    \centering
    \includegraphics[width=1.0\linewidth]
    {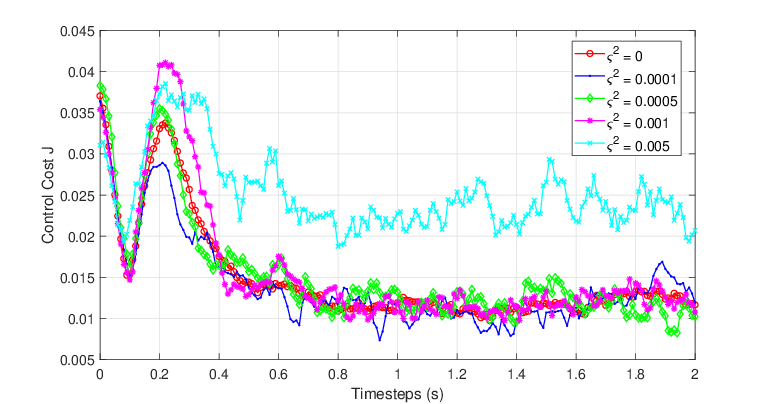}
    \caption{\change{Control cost in~\eqref{eq:our_stabilitycost} under additive noise in the received state measurements during evaluation.}}
    \label{fig:closedloop_distri_shift}
\end{figure}

To evaluate the effect of perturbations in the received state measurements and assess the impact of closed-loop distribution shift, additive Gaussian noise was introduced to the state measurements during evaluation.
Specifically, the system state received by the controller is considered as $\Tilde{\mathbf{x}}_{t} = \mathbf{x}_t + \mathbf{n}_t $, if $a_t = 1$, where $\mathbf{n}_t \sim \mathcal{N}(0, \varsigma^2)$.
The noise represents the aggregate effect of practical implementation imperfections that may affect the received state measurements, such as measurement uncertainty, quantization, and coding/decoding errors, without explicitly modeling each source individually.
Importantly, this noise was not present during training, thereby introducing a closed-loop distribution shift. 
The experiment evaluates the controller's performance when operating under perturbed state measurements.

Fig.~\ref{fig:closedloop_distri_shift} illustrates the evolution of the control cost~\eqref{eq:our_stabilitycost} over time for different noise levels, where the noise variance $\varsigma^2$ ranging from $0$ to $0.005$. 
For small to moderate noise intensities, the control cost remains close to the nominal (noise-free) case, indicating strong robustness of both the learned embedding representation and the control strategy.
Furthermore, performance degradation is observed at higher noise variance such as $\varsigma^2 = 0.005$, where the control cost does not diverge.
It indicates that under large disturbances, the proposed model is unable to maintain the desired control performance. 
These findings suggest that the proposed method generalizes well beyond the training distribution and maintains satisfactory control performance when the received state measurements are subject to small perturbations, which may arise from measurement uncertainty, quantization, or coding-related effects, without explicitly modeling these sources during training.

\subsubsection{Extrapolation}\label{supplementary:extrapolation}

\begin{figure}[t]
    \centering
    \includegraphics[width=\linewidth]{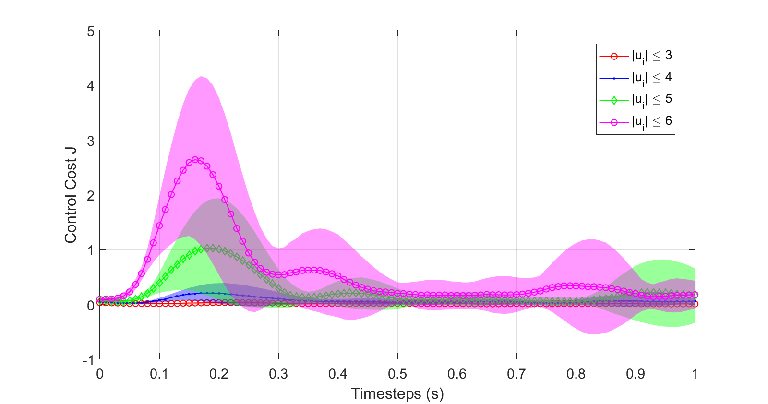}
    \caption{\change{The control cost $J$ vs. time steps for different control action magnitude bounds in inference phase.}}
    \label{fig:extrapolation}
\end{figure}

To evaluate the model’s ability to extrapolate to unseen operating conditions, we conducted an experiment in which the admissible control input bounds were modified during the inference phase.
The proposed model was originally trained under the constraint, $|u_i| \leq 3$ where $u_i$ denotes the control action.
After training, we tested the controller with the upper bound on the control action magnitudes defined as $|u_i| \leq 3, 4, 5,$ and $6$.
This allows assessment of the controller’s performance beyond the control domain encountered during training.

The results shown in Fig.~\ref{fig:extrapolation} indicate that when the control action magnitude remains within the training constraint,i.e., $|u_i| \leq 3$, the control cost $J$ is minimal and stable. 
When the admissible bound is slightly increased to $|u_i| \leq 4$, the model still maintains relatively low cost, indicating reasonable generalization to mildly unseen conditions. 
However, as the control bound increases further to $|u_i| \leq 5$ and $|u_i| \leq 6$, the control cost grows substantially and exhibits stronger oscillations. 
This behavior suggests that the model’s performance degrades when operating significantly outside the training distribution.
In conclusion, the model shows strong performance within its design range and acceptable robustness under moderately unseen conditions, highlighting its reliability and practical applicability.

\subsubsection{\gls{sc} transmission power usage with \gls{snr} threshold and rician factor}

\begin{figure}[t]
    \centering
    \includegraphics[width=1\linewidth]
    {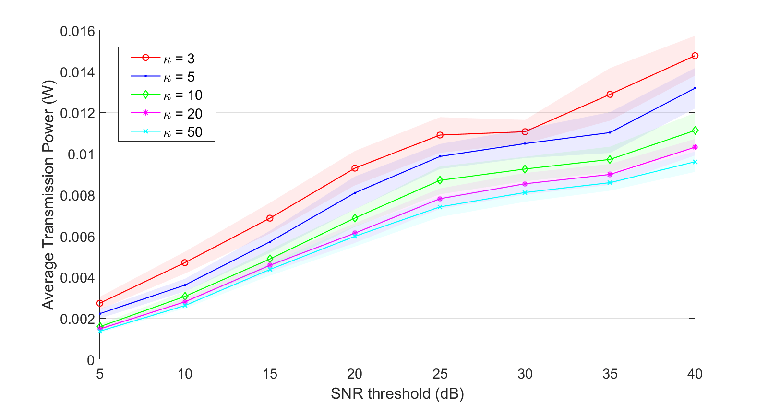}
    \caption{\change{\gls{sc} transmission power with different \gls{snr} threshold with different rician factor.}}
    \label{fig:transmission_power_vs_snr_vs_kappa}
\end{figure}

We have analyzed the impact of the rician factor $\kappa$ and \gls{snr} threshold on average \gls{sc} transmission power usage.
To this end, we conducted simulations over $1000$ timesteps for different values of $\kappa$ and $\gamma_0$, in double pendulum setting with $h'(u_i) ={u}_{i} - \frac{1}{3}{u_i}^3$ control action. 
As shown in Fig.~\ref{fig:transmission_power_vs_snr_vs_kappa}, the average power of \gls{sc} transmissions ($\frac{1}{T}\sum_{t=1}^T p_{\text{SC},t}$) increases with the $\gamma_{0}$, which is expected since higher $\gamma_0$ necessitate.
Furthermore, it is evident that lower $\kappa$ such as $\kappa = 3$ and $\kappa = 5$ require more transmission power than those with higher $\kappa$ such as $\kappa = 20$ and $\kappa = 50$ in each \gls{snr}.
This is because a lower $\kappa$ corresponds to a weaker \gls{los} component relative to the scattered components in the wireless channel, leading to more severe fading conditions. 
As a result, more power is required to ensure reliable communication. 
Conversely, higher rician-factors indicate stronger \gls{los} components and more stable channels, allowing for lower power consumption to achieve the same reliability.

\section{Conclusion}\label{sec:6}
In this research, we propose a solution that consists of a Deep Koopman operator model for planning control actions and predicting system states in nonlinear, control-non-affine \gls{wncs} and a scheduling algorithm to minimize number of \gls{sc} transmissions in order to optimize limited wireless communication resources. 
Simulation results indicate that the proposed model effectively controls nonlinear, control-non-affine \gls{wncs} by minimizing the objective function, thereby outperforming existing approaches.
As future work, this Deep Koopman-based model can be extended to multi-agent \gls{wncs}, such as vehicle platooning, where coordinating control and communication across multiple connected vehicles introduces additional challenges.

\section*{Acknowledgment}
The authors used \gls{ai} tools solely to improve the grammar and readability of the manuscript. 
The authors take full responsibility for the final content.

\bibliographystyle{IEEEtran}
\bibliography{bib/reference.bib, additionalReference.bib, bib/conf_short, bib/jour_short}

\begin{IEEEbiography}
[{\includegraphics[width=1in,height=1.25in,clip,keepaspectratio]{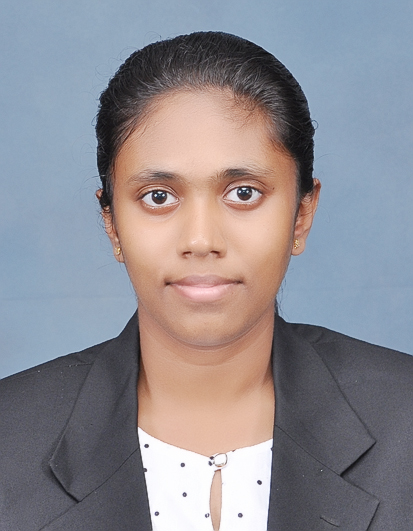}}]
{Rasika~Vijithasena}
received the B.Sc. degree (honors) in software engineering from the University of Kelaniya, Kelaniya, Sri Lanka, in 2019, and the M.Sc. degree in computer science from the University of Moratuwa, Moratuwa, Sri Lanka, in 2022.
She was a Lecturer (Probationary) at University of Moratuwa, Sri Lanka from 2021 to 2022.
She is currently pursuing the Ph.D. degree in communications engineering at the University of Oulu, Oulu, Finland.
Her research interests include machine learning, wireless communications, wireless networked control systems, and joint communication and control design for resource-efficient and reliable wireless systems.
\end{IEEEbiography}

\begin{IEEEbiography}
[{\includegraphics[width=1in,height=1.25in,clip,keepaspectratio]{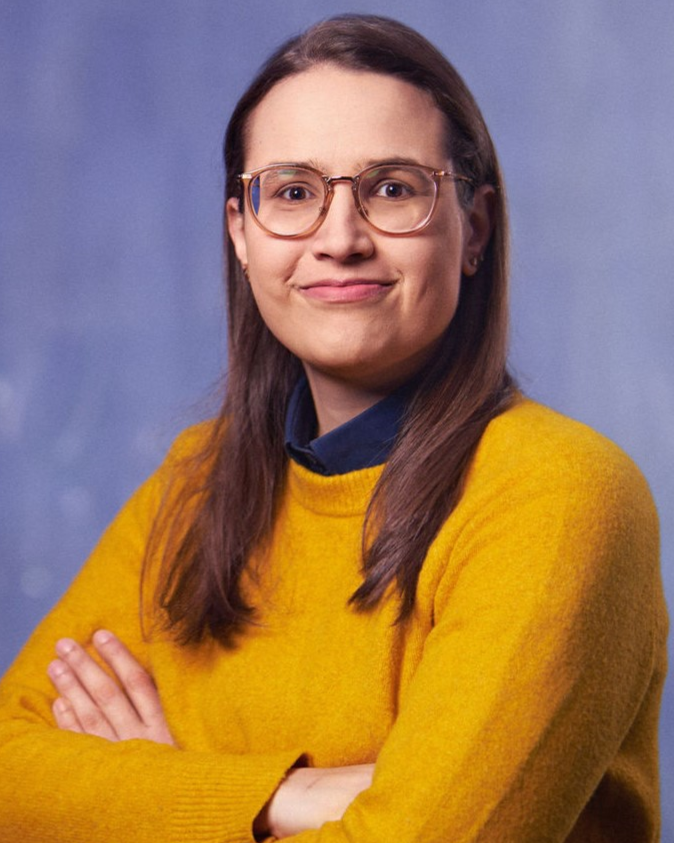}}]
{Rafaela~Scaciota}
received the B.Sc. degree in control and automation engineering, and the M.Sc. and D.Sc. degrees in telecommunications from the Federal University of Technology—Paraná (UTFPR), Curitiba, Brazil, in 2017, 2018, and 2022, respectively. In 2022, she was a Guest Researcher with the IT Center for Science (CSC), Finland, under the HPC-Europe program. From 2022 to 2025, she was a Postdoctoral Researcher with the University of Oulu, Finland, where she led the Proof-of-Concept ICON Group. She is currently a Research Engineer with CEA-Leti, Grenoble, France. Her research interests include wireless networked control systems, communication and control co-design, optimization, energy
efficiency, energy harvesting, and machine learning.
\end{IEEEbiography}

\begin{IEEEbiography}
[{\includegraphics[width=1in,height=1.25in,clip,keepaspectratio]{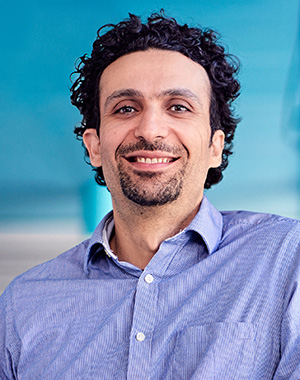}}]
{Mehdi~Bennis}
Mehdi Bennis is a full (tenured) Professor at the Centre for Wireless Communications, University of Oulu, Finland, IEEE Fellow and head of the intelligent connectivity and networks/systems group (ICON). 
His main research interests are in radio resource management, game theory and distributed AI in $5$G/$6$G networks. 
He has published more than $300$ research papers in international conferences, journals and book chapters. He has been the recipient of several prestigious awards including the 2015 Fred W. Ellersick Prize from the IEEE Communications Society, the 2016 Best Tutorial Prize from the IEEE Communications Society, the 2017 EURASIP Best paper Award for the Journal of Wireless Communications and Networks, the all-University of Oulu award for research, the 2019 IEEE ComSoc Radio Communications Committee Early Achievement Award and the 2020-2026 Clarviate Highly Cited Researcher by the Web of Science.
\end{IEEEbiography}

\begin{IEEEbiography}
[{\includegraphics[width=1in,height=1.25in,clip,keepaspectratio]{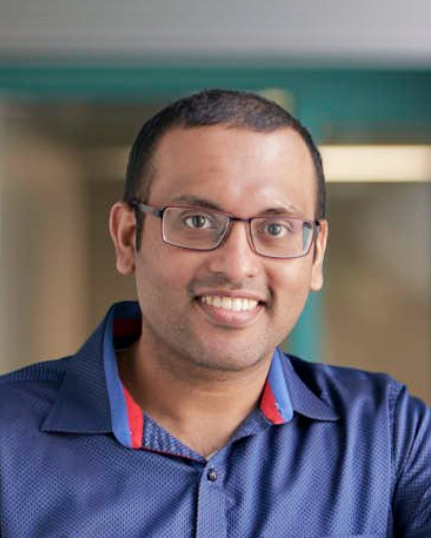}}]
{Sumudu~Samarakoon}
received the B.Sc. degree (honors) in electronic and telecommunication engineering from the University of Moratuwa, Moratuwa, Sri Lanka, in 2009, the M.Eng. degree from the Asian Institute of Technology, Khlong Nueng, Thailand, in 2011, and the Ph.D. degree in communication engineering from the University of Oulu, Oulu, Finland, in 2017. 
He is currently an Associate Professor with the Centre for Wireless Communications, University of Oulu. His main research interests are in multi-agent systems, semantic communication, machine learning at wireless edge, and game theory. 
He leads ``Distributed AI’’ theme under the strategic research area of ``Intelligence on the Edge’’ in 6G Flagship at University of Oulu. 
Dr. Samarakoon received the Best Paper Award at the European Wireless Conference, Excellence Awards for innovators and the outstanding doctoral student in the Radio Technology Unit, CWC, University of Oulu, in 2016. 
He was also a Guest Editor of Telecom (MDPI) special issue on ``Millimeter wave communications and networking in 5G and beyond.’’

\end{IEEEbiography}


\end{document}